\let\kernellabel\label 
\documentclass[aps,prx,reprint,amsmath,amssymb,superscriptaddress,floatfix]{revtex4-2}
\usepackage{graphicx,xcolor,array}
\usepackage{microtype}
\let\label\kernellabel
\makeatletter\let\ltx@label\kernellabel\makeatother 
\usepackage[colorlinks=true,allcolors=blue!50!black]{hyperref}
\usepackage{orcidlink}
\makeatletter\let\auto@bib@innerbib\@empty\makeatother 
\newcommand{\doilink}[1]{\href{https://doi.org/#1}{doi:\nolinkurl{#1}}}
\newcommand{\NV}{NV$^-$}
\newcommand{\SZ}{\langle S_z\rangle}
\begin{document}
\raggedbottom
\title{Origin of the room-temperature Faraday effect of nitrogen-vacancy spins\texorpdfstring{\\}{ } and its implications for light-spin interfaces}

\author{Shuyuan Chen\,\orcidlink{0000-0001-7576-576X}}
\affiliation{Helmholtz-Institut Mainz, 55128 Mainz, Germany}
\affiliation{GSI Helmholtzzentrum f{\"u}r Schwerionenforschung GmbH, 64291 Darmstadt, Germany}
\affiliation{School of Electronics, Peking University, Beijing 100871, China}

\author{Lennart H. Bosch\,\orcidlink{0009-0008-5798-9629}}
\affiliation{Institute of Theoretical Physics, Ulm University, 89081 Ulm, Germany}

\author{Stuart M. Graham\,\orcidlink{0000-0002-3116-3676}}
\affiliation{Department of Physics, University of Warwick, Coventry CV4 7AL, United Kingdom}

\author{Xian Shi\,\orcidlink{0000-0003-2004-4150}}
\affiliation{Helmholtz-Institut Mainz, 55128 Mainz, Germany}
\affiliation{Johannes Gutenberg-Universit{\"a}t Mainz, 55128 Mainz, Germany}

\author{A. T. M. Anishur Rahman\,\orcidlink{0000-0001-9763-7259}}
\affiliation{E184 BAI, Watford, United Kingdom}

\author{Arne Wickenbrock\,\orcidlink{0000-0001-5540-7519}}
\affiliation{Helmholtz-Institut Mainz, 55128 Mainz, Germany}
\affiliation{GSI Helmholtzzentrum f{\"u}r Schwerionenforschung GmbH, 64291 Darmstadt, Germany}
\affiliation{Johannes Gutenberg-Universit{\"a}t Mainz, 55128 Mainz, Germany}

\author{Dmitry Budker\,\orcidlink{0000-0002-7356-4814}}
\email[Contact author: ]{budker@uni-mainz.de}
\affiliation{Helmholtz-Institut Mainz, 55128 Mainz, Germany}
\affiliation{Johannes Gutenberg-Universit{\"a}t Mainz, 55128 Mainz, Germany}
\affiliation{Department of Physics, University of California, Berkeley, California 94720, USA}

\author{Gavin W. Morley\,\orcidlink{0000-0002-8760-6907}}
\affiliation{Department of Physics, University of Warwick, Coventry CV4 7AL, United Kingdom}

\author{Martin B. Plenio\,\orcidlink{0000-0003-4238-8843}}
\affiliation{Institute of Theoretical Physics, Ulm University, 89081 Ulm, Germany}
\affiliation{Center of Integrated Quantum Science and Technology (IQST), Ulm University, 89081 Ulm, Germany}

\begin{abstract}
At room temperature, phonon broadening obscures the optical fine structure of nitrogen-vacancy (\NV) centers in diamond without eliminating the coupling between light and spin. We use broadband magneto-optical spectroscopy to identify what information about the spin remains accessible, which optical transitions show a reduced spin response, and why dispersive spin readout and coherent optical control respond so differently to the same phonon broadening. We orient the spins by optical pumping and microwaves and measure their circular birefringence and dichroism between 421 and 780\,nm at 430\,K and near the zero-phonon line (ZPL) at 350--430\,K. The rotation and ellipticity spectra agree with the Kramers-Kronig relations without an adjustable scale factor. We find that transitions throughout the vibronic band carry information about the sign of the spin projection. By the first-moment theorem, the centers of gravity of the two circular absorption bands for a fully oriented spin are separated by the intrinsic spin-orbit splitting of the $^3E$ excited state. The theorem constrains the response of the whole band but does not specify how individual vibronic transitions contribute. At 430\,K the ZPL shift is $(3.0\pm1.3)\%$ of the band shift. Our analysis indicates that phonon-driven hops between orbital branches interrupt the optical coherence and therefore broaden the ZPL rather than average its shift to zero. We then introduce a criterion for assessing light-spin interfaces: the ratio $\zeta$ of a spin-dependent energy in the excited state to the optical width. For the spin-orbit shift of \NV{} near room temperature, $\zeta_\parallel$ is of order $10^{-4}$ for both the band and the ZPL. Dispersive interfaces, such as Faraday readout and vector light shifts, are first order in this ratio and remain observable near room temperature. For the two strongly overlapping transitions we consider, the contrast of electromagnetically induced transparency (EIT) is second order in the ratio $\zeta_\perp$ of spin-mixing energy to homogeneous linewidth. By combining optical pumping and microwaves with polarimetry, we can apply the same light-spin interface analysis to other spin defects with orbitally degenerate excited states.
\end{abstract}
\maketitle

\section{Introduction}
Faraday rotation by spin-polarized atoms couples the polarization of light to the atomic spin. Far from resonance, the circular birefringence of an oriented vapor reads out the spin with little absorption, and this readout underlies optical magnetometry\,\cite{Happer1972,Budker2002,Budker2007}. Accumulated over an optical depth much larger than unity, the rotation also enables quantum nondemolition measurements and quantum interfaces between light and atomic ensembles\,\cite{Hammerer2010}.

The electric dipole does not act on the spin, so light senses the spin only through spin-dependent energies of the excited state. For the circular birefringence that rotates the polarization, this energy is the spin-orbit splitting. Relative to the scalar optical response, the rotation therefore scales with the ratio of this splitting to the optical linewidth or to the detuning\,\cite{Deutsch2010,Auzinsh2010}. The rotation does not require this splitting to be resolved. In contrast, coherent Raman coupling between spin states can be weak when the amplitudes through unresolved excited levels nearly cancel\,\cite{Cline1994}. This coupling is the basis of electromagnetically induced transparency (EIT) and of quantum memories\,\cite{Fleischhauer2005,Hammerer2010}.

In solids, the paramagnetic Faraday effect and the magnetic circular dichroism (MCD) of color centers have long served to measure excited-state spin-orbit splittings\,\cite{Karlov1963,Luty1964,Mort1965}, although the vibronic bands of these centers are broader than the splittings by orders of magnitude. Two results of that work are central here. First, the whole band carries the intrinsic splitting. For a fully oriented spin, the centers of gravity of the two circular absorption bands are separated by the spin-orbit splitting of the electronic excited state before any reduction by the coupling to the lattice; the first moment of the MCD gives this separation\,\cite{Henry1965}. Second, the zero-phonon line (ZPL) carries a reduced splitting. At low temperature the ZPL can select a single vibronic doublet. For this doublet the orbital angular momentum, and hence the axial spin-orbit splitting, can be a fraction $p$ of the electronic value. We call $p$ the Ham reduction factor\,\cite{Ham1965}. In $F^+$ centers in CaO, both quantities were obtained from one band: the intrinsic splitting from the moments of the band and the reduced splitting from its ZPL\,\cite{Kemp1968,CaO1971}. $R$ centers in KCl gave a reduction factor in the same way\,\cite{MerleDuval1968}. In the CaO experiments, the Faraday rotation was switched with microwaves that saturate the ground-state spin resonance, which isolates the paramagnetic part of the signal\,\cite{Kemp1968}. The spins were polarized thermally, at liquid-helium temperatures in fields of about 1\,T.

Optically addressable spin defects\,\cite{Awschalom2018,Wolfowicz2021} have relied on zero-phonon transitions for spin-resolved optical control. These transitions are resolved only at cryogenic temperatures. The negatively charged nitrogen-vacancy (\NV) center in diamond is the prototype\,\cite{Doherty2013}. At liquid-helium temperatures its ZPL resolves the fine structure of the $^3E$ excited state, with splittings of a few gigahertz\,\cite{Batalov2009,Doherty2011}. These splittings are reduced by the Jahn-Teller effect: the spin-orbit splitting of the ZPL is $2p\lambda$, with $p\lambda/h=5.33$\,GHz\,\cite{Batalov2009,Bassett2014}, where $\lambda$ is the intrinsic spin-orbit energy. First-principles calculations give $\lambda/h=16$--27\,GHz and $p=0.24$--0.30\,\cite{Thiering2017,Jin2025,Benedek2025}. Single-spin Faraday rotation\,\cite{Buckley2010}, coherent population trapping\,\cite{Santori2006}, EIT\,\cite{Acosta2013}, and spin-photon entanglement\,\cite{Togan2010} rely on this resolved structure.

On warming, the structure is lost. Phonons drive hops between the two orbital branches of $^3E$ and broaden the ZPL\,\cite{Fu2009}. At room temperature its homogeneous width, extrapolated from measurements up to 140\,K, is about 1\,THz\,\cite{Liu2021}. The hops also average the excited-state spin\,\cite{Rogers2009,Ernst2023,Happacher2023}, and over the same temperatures the zero-phonon MCD decreases\,\cite{Rogers2009}. At room temperature the \NV{} spin is therefore read out through the spin-dependent intersystem crossing, either by fluorescence or by absorption\,\cite{Doherty2013,Jensen2014}. In their usual implementations, both methods distinguish $m_s=0$ from $|m_s|=1$ but not the two signs of $m_s$.

Oriented \NV{} spins were recently found to rotate the polarization of 532\,nm light at room temperature\,\cite{Kashtiban2026}. The rotation has opposite signs for the spin projections $m_s=+1$ and $-1$ of the ground-state triplet and was used for spin readout and magnetometry. The signal was attributed to the $A_1$ and $A_2$ levels of $^3E$, and room-temperature EIT and spin-photon entanglement were considered as possible next steps\,\cite{Kashtiban2026}.

Phonon broadening obscures the optical fine structure but leaves a measurable coupling between light and spin. To establish what this coupling permits, we distinguish two processes. In Faraday readout, light acquires a phase that depends on the spin orientation. In EIT, light prepares a coherent superposition of spin states that absorbs weakly. We compare the conditions for these processes when the optical transitions overlap.

Here we measure the rotation and ellipticity spectra of oriented \NV{} spins from 421 to 780\,nm, across the whole vibronic band. Optical pumping with 532\,nm light polarizes the spins into $m_s=0$, and microwaves then transfer population to $m_s=+1$ or $-1$, which orients the spins along the NV axis. Optical pumping thus replaces the thermal polarization of the earlier experiments, and switching the microwaves isolates the spin-odd signal, as it did in CaO\,\cite{Kemp1968}. Because we reverse the spin at a fixed magnetic field, the orbital Zeeman contribution, common to the two spin states, cancels in the spin-odd signal. With the moment analysis of Refs.\,\cite{Henry1965,CaO1971}, we then isolate the axial spin-orbit term of $^3E$ for one orientation class of centers.

The pump light also heats the diamond to 350--430\,K. The ZPL is then 3.4--3.8\,THz wide, more than 300 times the splittings of the excited-state fine structure. As at room temperature, the fine structure is therefore not resolved.

The whole vibronic band carries spin information. We measure rotation and ellipticity from 421 to 780\,nm. Each spectrum reproduces the main features of the other through a Kramers-Kronig transform with no adjustment of the scale. From the ellipticity we obtain the separation of the two circular absorption centroids. We use half this separation as the band shift.

A narrow line need not improve spin readout. The first-moment theorem constrains the band shift but does not specify the contributions of individual vibronic transitions. At 430\,K the ZPL is 28 times narrower than the band and its shift is $(3.0\pm1.3)\%$ of the band shift. The shift thus occupies about the same fraction of the width in the two cases.

Optical readout and coherent control respond differently to broadening. We denote the ratio of a spin-dependent energy to the optical width by $\zeta$. For Faraday rotation and the vector light shift, the relevant energy is a shift of the optical transitions. For a dark resonance, it is the interaction that mixes the spin states. When the optical lines overlap strongly, the rotation is first order in the former ratio, whereas the dark-resonance contrast in our model is second order in the latter.

The distinction between the whole band and a single line follows from the Franck-Condon principle. Circularly polarized light excites the electron before the nuclei move. By summing over all final states we recover the mean excitation energy for each polarization. At the ZPL, light selects a subset of vibronic states with orbital moments that depend on the coupling between the electron and the lattice. In our model phonon-driven orbital transitions interrupt the optical coherence, broadening the line without averaging its shift to zero.

Two practical consequences follow. First, on the anti-Stokes side of the band, absorption requires energy from a thermal vibration, whereas the refractive index depends on transitions throughout the band. We can therefore read out the spin at wavelengths where the centers absorb little light. Second, even a sizable rotation can coexist with a weak dark resonance. For the two mixed levels we consider in \NV{}, a spin superposition that is dark for one optical transition is bright for its neighbor. When the two lines overlap, both superpositions absorb at nearly the same rate. We compare the conditions for dispersive readout and coherent control in atoms, molecules\,\cite{Roggors2026}, and spin defects.

We describe the experiment in Sec.\,\ref{sec:experiment} and present the spectra in Sec.\,\ref{sec:results}. In Sec.\,\ref{sec:origin} we derive the optical response of an oriented spin from the properties of the $^3E$ state and compare it with the spectra. We discuss the implications for light-spin interfaces in Sec.\,\ref{sec:interface} and present conclusions and an outlook in Sec.\,\ref{sec:conclusion}.

\section{Spin initialization and polarimetry}
\label{sec:experiment}
\begin{figure*}[t]
\includegraphics[width=\textwidth]{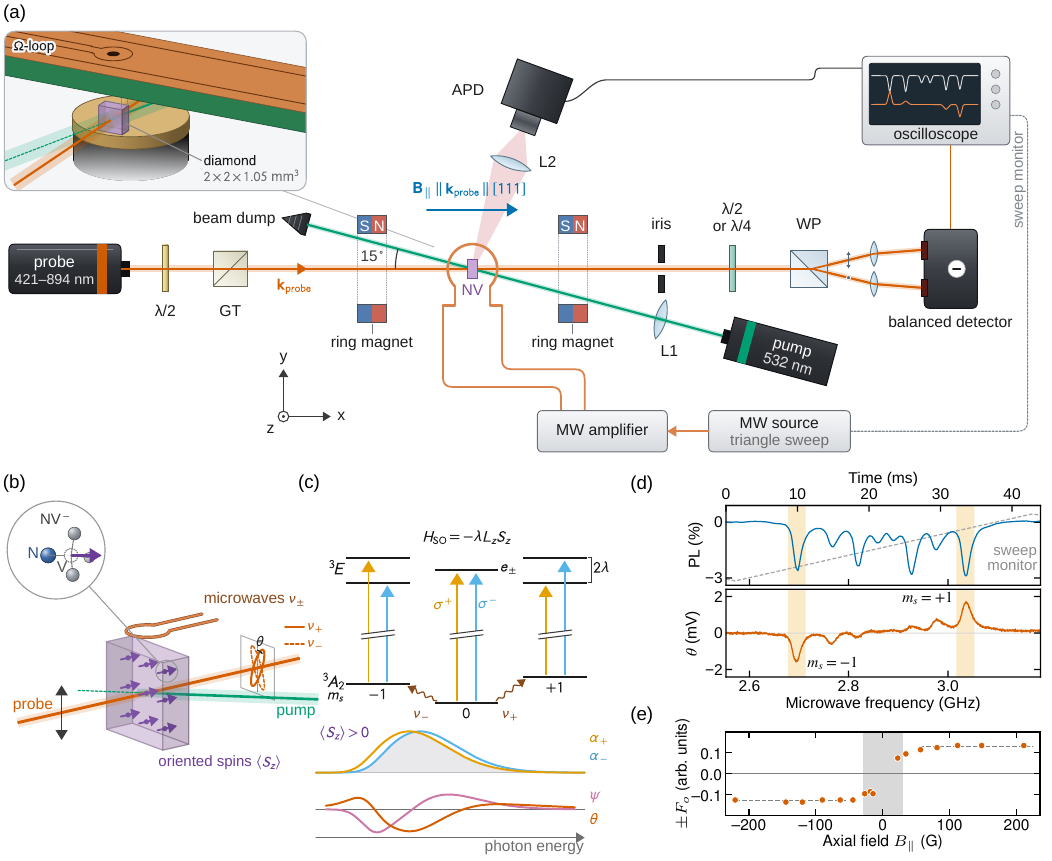}
\caption{Apparatus and measurement principle. (a)~Apparatus, top view. GT, Glan-Taylor polarizer; $\lambda/2$ and $\lambda/4$, half- and quarter-wave plates; WP, Wollaston prism; L1, L2, lenses; APD, avalanche photodiode; MW, microwaves. The wave plate before the WP selects the detection of rotation or ellipticity; the iris blocks scattered pump light. $B_\parallel$: component of the magnetic field along the probe. Inset: diamond below the $\Omega$-shaped microwave loop, with the concentric pump and probe beams ($1/e^2$ diameters 1.5 and 1.2\,mm). (b)~Axial class: \NV{} centers with their axis along the probe. (c)~Measurement principle. Microwaves at $\nu_\pm$ transfer population from $m_s=0$ to $\pm1$. For $m_s=\pm1$, the spin-orbit term $-\lambda L_zS_z$ splits the orbital branches $e_+$ and $e_-$ of $^3E$ ($L_z=\pm1$) by $2\lambda$; $\sigma^\pm$ light excites $e_\pm$. The absorption bands $\alpha_+$ and $\alpha_-$ of an oriented spin are therefore shifted in opposite directions. Their difference, the circular dichroism, gives the ellipticity $\psi$, and the accompanying circular birefringence the rotation $\theta$. (d)~One microwave sweep at 637.2\,nm and 2.2\,W: fluorescence (PL), sweep monitor (dashed), which converts time (top axis) into microwave frequency (bottom axis), and polarimeter signal in the rotation setting, with the sign of $\theta$; 1\,mV corresponds to 4.4\,$\mu$rad (Appendix\,\ref{app:polarimetry}). Shaded: resonances of the axial class. (e)~Half the difference between the signals at the lower- and the upper-frequency resonance against the axial field, measured with a 637\,nm probe that is collinear with the magnetic field. It equals $F_o$ of Eq.\,(\ref{eq:Fo}) for $B_\parallel>0$ and $-F_o$ for $B_\parallel<0$, because reversing the field exchanges the spin states that the two resonances populate. Dashed: plateaus; shaded: fields at which the resonances of the four classes overlap.}
\label{fig:setup}
\end{figure*}

We describe here how we orient the \NV{} spins, how we measure the polarization and transmission of the probe light, and how we obtain the spin-odd signal. The instruments and the details of calibration and analysis are given in Appendix\,\ref{app:exp}.

\subsection{Sample and spin orientation}
\label{sec:sample}
We use a $[111]$-cut diamond grown at high pressure and high temperature, characterized as sample S2 in Refs.\,\cite{Acosta2009,Li2021}. The diamond is 1.05\,mm thick, has a surface of about $2\times2$\,mm$^2$, and contains 49\,ppm of substitutional nitrogen. Electron irradiation and annealing produced about 13\,ppm of \NV, uncertain by a factor of two\,\cite{Acosta2009,Jarmola2012}; the absorption at 532\,nm with the cross section of Ref.\,\cite{Wee2007} gives about 6\,ppm.

Figure\,\ref{fig:setup}(a) shows the arrangement of the experiment. A continuous 532\,nm pump beam polarizes the \NV{} spins. A linearly polarized probe beam crosses the diamond close to $[111]$, at $15^\circ$ to the pump. The pump and probe beams are concentric, with $1/e^2$ diameters of 1.5 and 1.2\,mm, both inside the $2\times2$\,mm$^2$ entrance face.

The probe light comes from an optical parametric oscillator, tunable from 450 to 650\,nm, and from diode lasers at 421, 669, 737, 780, 852, and 894\,nm. At the last two wavelengths, beyond the band, the rotation and the ellipticity are indistinguishable from zero. The probe is weak compared with the pump: at the band maximum and a pump power of 2.2\,W, 30\,mW of probe light excites the centers at about 3\% of the rate at which the pump excites them, on the beam axis at the entrance face. The rotation changes by at most about 10\% with the probe power (Appendix\,\ref{app:exp}).

The pump light also heats the diamond. We use pump powers $P$ of 0.8--2.2\,W. We obtain the temperature $T$ of the diamond from the zero-field splitting of the ground-state spin, which decreases on warming\,\cite{Acosta2010,Cambria2023}; this reading is weighted toward the front of the diamond, where the fluorescence comes from. As an independent check, we use the absorption on the low-energy side of the ZPL. Light there is absorbed together with a thermal phonon, so this absorption grows on warming\,\cite{Davies1974,Tran2019}; it averages over the thickness of the diamond. The two readings agree within 8\,K, consistent with a temperature that is nearly uniform through the diamond. A straight line fitted to them, $T=303\,\mathrm K+56\,\mathrm{K\,W^{-1}}\times P$, converts our pump powers into 350--430\,K (Appendix\,\ref{app:exp}). Because the pump power determines the spin polarization and the temperature together, we compare quantities measured at the same pump power, or ratios of quantities measured together.

The \NV{} centers fall into four classes according to the direction of their axis. We probe the axial class, with its axis parallel to the probe, as Fig.\,\ref{fig:setup}(b) illustrates. A field of about 70\,G, tilted from $[111]$ by up to $18^\circ$, is applied with ring magnets. Its axial component $B_\parallel$ splits the resonances $m_s=0\leftrightarrow\pm1$ of the axial class, which lie at the frequencies $\nu_\pm$. The axes of the three inclined classes lie at $70.5^\circ$ to $[111]$, and their resonances fall between $\nu_-$ and $\nu_+$. In the measurement of Fig.\,\ref{fig:setup}(d), at $(67\pm5)$\,G and $(12\pm6)^\circ$ to $[111]$, the tilt separates the resonances of the inclined classes into three pairs.

Optical pumping populates $m_s=0$. We sweep the microwaves over $\pm300$\,MHz around 2.87\,GHz. At $\nu_+$ they transfer population of the axial class from $m_s=0$ to $+1$, and at $\nu_-$ from $m_s=0$ to $-1$. At each resonance, optical pumping and microwave transfer thus create an orientation of the axial class along the probe,
\begin{equation}
 \SZ=\rho_{+1}-\rho_{-1}\,,
 \label{eq:orientation}
\end{equation}
where $\rho_{m_s}$ is the population of the sublevel $m_s$. The two resonances create orientations of opposite sign.

The orientation makes the diamond circularly birefringent and circularly dichroic for light along the NV axis. As sketched in Fig.\,\ref{fig:setup}(c) and derived in Sec.\,\ref{sec:origin}, the spin-orbit interaction in $^3E$ shifts the $\sigma^+$ and $\sigma^-$ absorption bands of an oriented spin in opposite directions. The circular birefringence rotates the polarization of the transmitted probe by an angle $\theta$. The circular dichroism $\Delta\alpha=\alpha_--\alpha_+$, the difference between the absorption coefficients for $\sigma^-$ and $\sigma^+$ light, makes the transmitted light elliptical, with an ellipticity $\psi=\Delta\alpha L/4$ for a path length $L$\,\cite{Budker2002,Azzam1977}.

\subsection{Rotation, ellipticity, and absorption}
\label{sec:polarimetry}

We analyze the polarization of the transmitted probe with a balanced polarimeter\,\cite{Budker2002}: a wave plate, a Wollaston prism with its axes at $45^\circ$ to the probe polarization, and a balanced photodetector [Fig.\,\ref{fig:setup}(a)]. A rotation of the probe polarization by a small angle $\theta$ changes the difference between the powers of the two beams leaving the prism in proportion to $\theta$. The orientation of the wave plate selects the measured quantity. With the axes of the plate along those of the prism, we measure the rotation $\theta$. To measure ellipticity, we align a plate axis with the incident polarization. Rotating the plate by $90^\circ$ reverses the ellipticity contribution while leaving the rotation contribution unchanged. Half the difference of the readings in angular units gives $\psi\sin\eta$, where $\eta$ is the retardance\,\cite{Azzam1977}. We use this procedure with a 633\,nm half-wave plate in the sideband. Near the ZPL, where $\sin\eta$ nearly vanishes for this plate, we use a 633\,nm quarter-wave plate (Appendix\,\ref{app:polarimetry}).

One calibration with a known rotation, made at 637\,nm with an uncertainty of 3\% (95\% confidence), therefore sets the scale of both $\theta$ and $\psi$. The Kramers-Kronig relations between them provide an independent test (Sec.\,\ref{sec:kk}).

We obtain the absorption coefficient $\alpha$ of the diamond from its transmission $\mathcal{T}=P_t/P_0$, where $P_0$ is the incident and $P_t$ the transmitted probe power, both measured at each wavelength. As a reference we use the transmission $\mathcal{T}_{894}$ at 894\,nm. At this wavelength, 0.56\,eV below the ZPL, the absorption of NV centers is less than $10^{-4}$ of that at the band maximum, as follows from the Kennard-McCumber relation between absorption and emission\,\cite{Kennard1918,McCumber1964}. By the Beer-Lambert law,
\begin{equation}
 \alpha=-\frac{1}{L}\ln\frac{\mathcal{T}}{\mathcal{T}_{894}}\,,
 \label{eq:alpha}
\end{equation}
with $L=1.05$\,mm. Reflection at the two surfaces of the diamond reduces $\mathcal{T}$ and $\mathcal{T}_{894}$ by nearly the same factor, which cancels in their ratio. The remaining wavelength dependence of the reflection changes the inferred absorption by up to about 0.1\,cm$^{-1}$, 0.2\% of the absorption at the band maximum. A wavelength-dependent change in collection efficiency enters the inferred absorption in the same way as attenuation (Appendix\,\ref{app:absorption}).

We measured $\alpha$ between 421 and 780\,nm at pump powers of 0, 1.0, and 2.2\,W. The pump lowers the absorption of the band by about 10\%. We therefore use the absorption spectrum measured at 2.2\,W, the pump power at which the rotation and ellipticity spectra were recorded.

Not all of this absorption comes from the centers that we orient. All four classes of \NV{} centers contribute to $\alpha$, as do neutral NV$^0$ centers and other defects of this nitrogen-rich diamond. We call the contribution of the other defects the background absorption. NV$^0$ and the background add to the absorption but not to the spin-odd signal. Beyond 700\,nm, on the anti-Stokes side of the band, the \NV{} absorption falls with a Boltzmann factor (Sec.\,\ref{sec:readout}), and the measured absorption is comparable with the uncertainty of our absorption measurement, as described in Appendix\,\ref{app:absorption}. The share of the axial class is given in Sec.\,\ref{sec:zpl}.

\subsection{Spin-odd signal}
\label{sec:signal}
We separate the response to the spin orientation from signals that depend only on the spin populations by comparing the two resonances of the axial class, which create orientations of opposite sign. We measure the polarimeter signal, the fluorescence, and the sweep monitor of the microwave source simultaneously, as Fig.\,\ref{fig:setup}(d) shows. With the sweep monitor, we convert time into microwave frequency.

At each axial resonance the fluorescence decreases as the microwaves transfer population out of $m_s=0$. We call the relative depth of the dip the fluorescence contrast $C$. To reduce the effect of the delayed spin response during the sweep, we use resonance areas rather than peak heights (Appendix\,\ref{app:exp}). For each transition $m_s=0\leftrightarrow\pm1$, we divide the signed polarimeter area by the probe power at the polarimeter and by the area of the simultaneous fluorescence dip. We denote the two ratios by $s_\pm$. Their half difference
\begin{equation}
 F_o=\tfrac12\left(s_--s_+\right)
 \label{eq:Fo}
\end{equation}
reverses with the sign of the orientation.

The spin-even part, $\tfrac12(s_-+s_+)$, is unchanged when the two resonances are interchanged. It contains the signals that depend on the spin populations but not on the sign of the orientation, because both resonances remove population from $m_s=0$. One example is a change in the charge state of the centers\,\cite{Aslam2013}. Another is linear dichroism of the axial class. For a probe along the NV axis it vanishes by the threefold symmetry of the center. A small tilt of the probe from the axis adds a part that follows the population of $m_s=0$ and has the same sign at both resonances.
The fluorescence dip measures how much population leaves $m_s=0$, whereas the polarization of the probe distinguishes the two signs of $m_s$. Normalizing to the fluorescence area accounts for variations in microwave transfer. The orientation per unit depletion still depends on optical pumping and spin relaxation (Appendix\,\ref{app:exp}). At fixed pump power, magnetic field, and sweep settings, we assume that the weak probe samples the same spin distribution at each wavelength. We therefore compare the spectra at a common reference contrast, $C=2.7\%$, from Fig.\,\ref{fig:setup}(d). We denote the resulting spin-odd rotation and ellipticity by $\theta$ and $\psi$, respectively.

\begin{figure*}[t]
\includegraphics{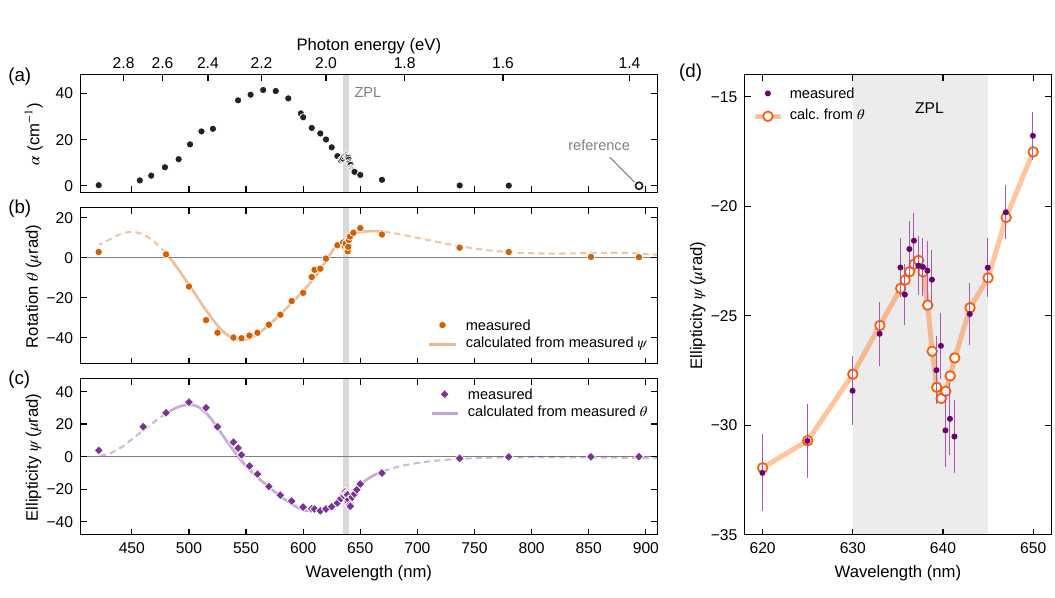}
\caption{Absorption, rotation, and ellipticity spectra at a pump power of 2.2\,W (430\,K). (a)~Absorption coefficient $\alpha$ of the diamond, Eq.\,(\ref{eq:alpha}). The maximum, 41\,cm$^{-1}$ at 565\,nm, corresponds to an optical depth of 4.3. Near the ZPL, 22 of the 31 measured values are shown for clarity; all are used in the analysis. Open circle: reference wavelength of 894\,nm. Top axis: photon energy. (b)~Rotation $\theta$: measured (points) and calculated from the measured ellipticity with Eq.\,(\ref{eq:kk}) (line). (c)~Ellipticity $\psi$: measured (points) and calculated from the measured rotation (line). (d)~Expanded view of (c) near the ZPL (shaded). Open orange circles show the ellipticity calculated from the measured rotation at each probe wavelength. The line guides the eye. In (b)--(d), no scale factor is adjusted between the measured and the calculated spectra, and $\theta$ and $\psi$ are the spin-odd signal $F_o$ for a fluorescence contrast of 2.7\%. In (b) and (c), the lines are dashed outside 480--670\,nm, where the calculated spectra depend on the continuation beyond the measured range. Error bars: one standard deviation, including the transfer of the calibration to each wavelength (Appendix\,\ref{app:polarimetry}).}
\label{fig:spectra}
\end{figure*}

\section{Rotation and ellipticity of oriented \texorpdfstring{NV$^-$}{NV-} spins}
\label{sec:results}
From the spectra of the spin-odd signal $F_o$ we obtain three results. (i)~The spin-odd rotation and ellipticity extend over the whole vibronic band and have the spectral shape expected for $\sigma^+$ and $\sigma^-$ absorption bands shifted in opposite directions. (ii)~The rotation and ellipticity spectra satisfy the Kramers-Kronig relations without an adjustable scale factor. (iii)~The spin-orbit shift of the ZPL is 0.06 times that of the adjacent phonon sideband.

With four tests we verify that $F_o$ arises from the orientation of the axial class and that the response is circular:
\begin{enumerate}
\item \emph{Field reversal.} Reversing the magnetic field exchanges the spin states that the upper and the lower resonance populate. With a probe collinear with the magnetic field, the difference between the signals at the two resonances then reverses sign [Fig.\,\ref{fig:setup}(e)].
\item \emph{Field strength.} From 56 to 210\,G the Zeeman splitting increases nearly fourfold, whereas $F_o$ changes by less than 15\%. This weak field dependence distinguishes the signal from rotation proportional to the applied field (Appendix\,\ref{app:theory}). The decrease below about 50\,G is consistent with faster relaxation between $m_s=+1$ and $-1$ at small splittings\,\cite{Myers2017}. Such transitions reduce the orientation without directly changing the fluorescence. At still lower fields the microwave resonances overlap, making it harder to prepare one spin orientation selectively.
\item \emph{Resonance signs.} The polarimeter signal reverses sign between the resonances of $m_s=+1$ and $-1$, whereas the fluorescence dips have the same sign at both [Fig.\,\ref{fig:setup}(d)]. Between 630 and 650\,nm, the spin-even part $\tfrac12(s_-+s_+)$ is only $(1.2\pm1.1)\%$ of $F_o$. Effects that are the same at both resonances are therefore negligible in the polarimeter signal, for example the decrease of the fluorescence, a change of the charge state, and linear dichroism from a tilted probe.
\item \emph{Circular probe.} Circular birefringence and dichroism leave a circularly polarized probe circularly polarized, whereas a linear anisotropy changes its polarization. With a circularly polarized probe at 637\,nm, in a magnetic field along $[111]$, the difference between the signals at the two axial resonances falls below 10\% of its value for the linearly polarized probe.
\end{enumerate}
Furthermore, with the probe beam blocked, we find that fluorescence reaching the photodiodes and electrical pickup of the microwaves contribute less than 0.5\% of $F_o$.

\subsection{Faraday effect across the vibronic band}
\label{sec:spectra}
The $^3A_2\to{}^3E$ absorption spectrum of \NV{} is a vibronic band\,\cite{DaviesHamer1976,Doherty2013}. The nuclei around the vacancy have different equilibrium positions in $^3A_2$ and $^3E$\,\cite{Alkauskas2014}. After an electronic transition, the nuclei are therefore displaced from their new equilibrium positions, and the vibrational state of the lattice can change in the transition. The final states are vibronic levels, the joint states of the electron and the lattice vibrations\,\cite{DaviesHamer1976,Kehayias2013}.

We distinguish three parts of the band. The ZPL at 637\,nm comprises the transitions in which no phonon is created or annihilated; the initial and the final level have the same vibrational quantum numbers. Transitions that create phonons form the phonon sideband on the high-energy side of the ZPL, which we call the Stokes side. At 350--430\,K, transitions from thermally excited vibrational levels of $^3A_2$ annihilate phonons and extend the band to the low-energy, anti-Stokes side. In this paper, ``the band'' denotes the whole vibronic band, the ZPL together with the phonon sideband on both of its sides. Most of the absorption occurs in transitions that create phonons. The absorption maximum at 565\,nm therefore lies on the high-energy side of the ZPL.

The spin-odd signal is present throughout the absorption band, from 421\,nm at the blue edge to 780\,nm, 0.36\,eV below the ZPL (Fig.\,\ref{fig:spectra}). It has the spectral shape expected for $\sigma^+$ and $\sigma^-$ absorption bands shifted in opposite directions [Fig.\,\ref{fig:setup}(c)]. For such bands, the circular dichroism, measured by the ellipticity, follows the derivative of the absorption band. The circular birefringence, measured by the rotation, is largest where the dichroism changes sign.

We observe both features. The ellipticity has opposite signs on the two sides of the band. The rotation reaches its largest magnitude, 40\,$\mu$rad, at 546\,nm, next to the sign change of the ellipticity at 547\,nm. The rotation itself changes sign at 621 and 482\,nm, and on the low-energy flank it decreases to 3\,$\mu$rad at 780\,nm. At the ZPL, both spectra show a narrow feature, which we analyze in Sec.\,\ref{sec:zpl}.

\subsection{Kramers-Kronig comparison}
\label{sec:kk}
Because we measure $\theta$ and $\psi$ with different settings of the polarimeter, we test their common scale, and the linearity of the response, with the Kramers-Kronig relations. The rotation and the ellipticity are the two parts of one response function, the complex rotation angle $\theta-i\psi=(\omega L/2c)(\tilde n_+-\tilde n_-)$, where $\omega$ is the angular frequency of the light and $\tilde n_\pm$ are the complex refractive indices for $\sigma^\pm$ light\,\cite{Budker2002,Stephens1970}. For a linear and causal optical response to the probe field, the two parts are connected by the Kramers-Kronig relations\,\cite{Lucarini2005,Stephens1970},
\begin{equation}
 \begin{aligned}
 \psi(E)&=\frac{2E}{\pi}\,\mathrm{P}\!\!\int_0^\infty\frac{\theta(E')}{E'^2-E^2}\,dE'\,,\\
 \theta(E)&=-\frac{2}{\pi}\,\mathrm{P}\!\!\int_0^\infty\frac{E'\psi(E')}{E'^2-E^2}\,dE'\,,
 \end{aligned}
 \label{eq:kk}
\end{equation}
where $E=\hbar\omega$ is the photon energy and P denotes the principal value. Each spectrum can therefore be calculated from the other. The two relations differ in form, because the rotation is an even and the ellipticity an odd function of the photon energy. This parity follows from the reality of the response in the time domain, because complex conjugation also exchanges $\sigma^+$ and $\sigma^-$ light\,\cite{Lucarini2005}. The pump prepares the oriented spins, and the relations apply to the response of this state to the weak probe (Sec.\,\ref{sec:sample} and Appendix\,\ref{app:exp}).

To evaluate Eq.\,(\ref{eq:kk}), we interpolate each measured spectrum with a smoothing spline and continue the spline linearly to zero outside the measured range\,\cite{Lucarini2005,Kuzmenko2005} (Appendix\,\ref{app:exp}). Figures\,\ref{fig:spectra}(b)--\ref{fig:spectra}(d) show each measured spectrum together with the spectrum calculated from the other. No scale factor is adjusted in this comparison.

The measured and the calculated spectra agree. Between 480 and 670\,nm, the rms difference between them is 4\% of the peak rotation and 6\% of the peak ellipticity. On the blue lobe of the ellipticity, between 480 and 525\,nm, the two spectra agree within 12\% of the local value. The ellipticity calculated from the measured rotation also reproduces the narrow feature at the ZPL [Fig.\,\ref{fig:spectra}(d)]. Outside 480--670\,nm, the calculated spectra depend on the continuation beyond the measured range.

\begin{figure}[!t]
\includegraphics[width=\columnwidth]{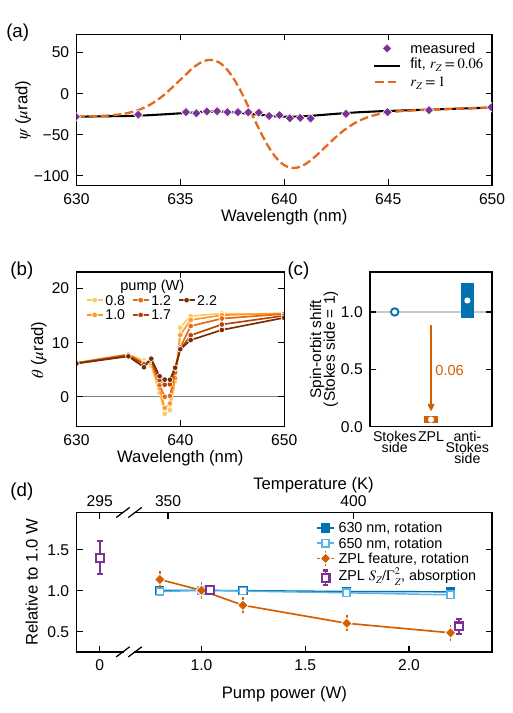}
\caption{Response of the zero-phonon line compared with the response of the adjacent sideband. (a)~Ellipticity at 2.2\,W: measured (points); fit of Eq.\,(\ref{eq:zplfit}), with $r_Z=0.06$ (solid line); and the same fit with the spin-orbit shift of the ZPL set equal to the shift of the sideband, $r_Z=1$ (dashed line). (b)~Rotation at five pump powers.  (c)~Spin-orbit shift of the ZPL and of the anti-Stokes side of the sideband, in units of the shift of the Stokes side; for the ZPL, $r_Z$ (open circle at 1). Bars: range of the results obtained with different descriptions of the ZPL and the sideband (Appendix\,\ref{app:vibronic}); the sideband dichroism is described as a shift. (d)~Dependence on pump power, in units of the values at 1.0\,W: sideband rotation at 630 and 650\,nm; ZPL feature in the rotation; and $S_Z/\Gamma_Z^2$ of the ZPL in absorption, measured at 0, 1.0, and 2.2\,W. Error bars: one standard deviation. Top axis: temperature of the diamond.}
\label{fig:zpl}
\end{figure}

With this agreement and the four tests above, we identify the spin-odd signal as the circular birefringence and circular dichroism of the oriented ground-state spins. This response is proportional to the spin orientation and is known as the paramagnetic Faraday effect\,\cite{Happer1972,Karlov1963,Luty1964}.

\subsection{Response of the zero-phonon line}
\label{sec:zpl}

At low temperature, the ZPL is the transition used for spin-resolved optical control of \NV\,\cite{Santori2006,Togan2010,Acosta2013}. Here we ask whether the ZPL keeps its spin-dependent response at 360 and 430\,K, and we use the adjacent phonon sideband as the reference [Fig.\,\ref{fig:zpl}(a)]. We proceed in three steps: we define the quantity to compare, obtain it from a fit, and test whether the result is a property of the final state in $^3E$. At the end we follow the ZPL feature with temperature.

We compare the two by their spin-orbit shifts rather than by the sizes of their spectral features. For an \NV{} center in $m_s=+1$, the spin-orbit interaction shifts the $\sigma^+$ and $\sigma^-$ absorption of a transition by $-a$ and $+a$\,\cite{Henry1965}. The shift $a$ is at most of the order of the intrinsic spin-orbit energy of $^3E$, a few tens of gigahertz (Sec.\,\ref{sec:3E}). It is small compared with every optical width: the ZPL, 3.4--3.8\,THz wide, is more than 100 times broader, and the band, 108\,THz wide, about 4000 times broader. The circular dichroism of each transition is then $-2a$ times the derivative of its line shape $\alpha/E$, the $A$ term of magnetic circular dichroism\,\cite{Stephens1970}. For the same shift, a narrow line therefore gives a larger dichroism than a broad one. The size of a spectral feature thus depends on the width of the line, whereas $a$ does not.

Between 630 and 650\,nm, the absorption is the sum of the ZPL, $\alpha_Z(E)$, and the sideband, $\alpha_{\rm SB}(E)$. The sideband varies on the scale of the phonon energies, and we represent it by a polynomial, as described in Appendix\,\ref{app:vibronic}. For light along $[111]$, each inclined class absorbs $5/9$ as strongly as the axial class\,\cite{DaviesHamer1976,Alegre2007}. The axial class thus accounts for a fraction $f=1/(1+3\times5/9)=3/8$ of the \NV{} absorption. For axial orientation $\SZ$, the circular dichroism is
\begin{equation}
\frac{\Delta\alpha(E)}{E}=-2f\SZ\,\frac{d}{dE}\left[a_{\rm SB}\,\frac{\alpha_{\rm SB}(E)}{E}+a_Z\,\frac{\alpha_Z(E)}{E}\right]\,,
\label{eq:zplfit}
\end{equation}
where the shifts $a_{\rm SB}$ and $a_Z$ are energies and dividing by the photon energy $E$ turns absorption coefficients into line shapes (Sec.\,\ref{sec:band}).

We fit the measured ellipticity with Eq.\,(\ref{eq:zplfit}) and, jointly, the measured rotation with the Kramers-Kronig transform of the ZPL term and a smooth background from the sideband (Appendix\,\ref{app:vibronic}). The narrow ZPL and the broad sideband separate by their widths. At 430\,K, the ratio of their shifts is
\begin{equation}
r_Z=\frac{a_Z}{a_{\rm SB}}=0.06\pm0.03\,.
\label{eq:rZ}
\end{equation}
The uncertainty covers the results obtained with different descriptions of the ZPL and the sideband (Appendix\,\ref{app:vibronic}). The weakness of the ZPL response is visible directly in the spectrum. If the ZPL were shifted as much as the sideband, $r_Z=1$, it would add a dispersive feature of 133\,$\mu$rad peak-to-peak to the ellipticity [dashed line in Fig.\,\ref{fig:zpl}(a)]. With the fitted $r_Z$, the ZPL term has a peak-to-peak amplitude of 8\,$\mu$rad [solid line in Fig.\,\ref{fig:zpl}(a)].

Within this narrow window, a shift of the sideband and a spin-dependent change of its strength give nearly the same smooth dichroism. We therefore express the sideband dichroism in this window as a shift, $a_{\rm SB}$, and use it as the reference for $r_Z$. 

To test whether the final state alone determines the shift, we examine the anti-Stokes sideband. Its transitions end on nearly the same levels as the ZPL. Near room temperature, the ZPL connects levels of $^3A_2$ and $^3E$ with the same vibrational quantum numbers, the vibrational ground state and the levels just above it; we call these levels of $^3E$ the low-lying vibronic levels. On the anti-Stokes side, at photon energies below that of the ZPL, a photon is absorbed together with a thermal phonon, and the transition reaches a level of $^3E$ within the thermal energy range of the low-lying levels. On the Stokes side, above the ZPL, the photon also creates phonons, and the transition reaches a level with additional vibrational quanta.

When we fit the two sides separately, the effective shift on the anti-Stokes side is $1.10\pm0.15$ times that on the Stokes side, where the uncertainty is determined in the same way as that of $r_Z$. This is more than ten times the shift of the ZPL [Fig.\,\ref{fig:zpl}(c)]. Thus proximity to the ZPL alone does not account for its small shift (Sec.\,\ref{sec:zpltheory}).

The ZPL feature in the spectra also decreases on warming [Fig.\,\ref{fig:zpl}(b)]. We ask whether this decrease reflects a smaller shift or only a weaker and broader line. By Eq.\,(\ref{eq:zplfit}), the dichroism of a line is its shift times the slope of its line shape, and the largest slope is proportional to the strength $S_Z$ of the line divided by its squared width $\Gamma_Z^2$. At a constant shift, the ZPL feature therefore decreases in proportion to $S_Z/\Gamma_Z^2$.

Both $S_Z$ and $\Gamma_Z$ change on warming. The ZPL loses strength to the sideband, because thermal phonons make transitions that absorb or emit a phonon more probable\,\cite{Davies1974}. The ZPL also broadens, because phonons drive faster hops between the two orbital branches of $^3E$\,\cite{Fu2009}. Between 1.0 and 2.2\,W (360 and 430\,K), $S_Z/\Gamma_Z^2$ measured in absorption decreases to $0.56\pm0.09$ of its value at 1.0\,W.

Over the same range, the ZPL feature in the rotation decreases to $0.48\pm0.11$ of its value at 1.0\,W [Figs.\,\ref{fig:zpl}(b) and~\ref{fig:zpl}(d)]. The sideband rotation measured in the same spectra changes by only 2\% at 630\,nm and by 5\% at 650\,nm, and we therefore use it as the reference for the NV spin polarization. The ratio of the shifts of the ZPL at the two temperatures is then $a_Z(430\,\mathrm K)/a_Z(360\,\mathrm K)=0.48/0.56=0.9\pm0.2$. Within this uncertainty, the broadening and the loss of strength account for the decrease of the ZPL feature.

\section{Origin of the spin-dependent Faraday effect}
\label{sec:origin}
To understand why the rotation survives, we distinguish two effects of lattice vibrations: a change in the spin-dependent shift and a broadening of the optical transitions. We first derive the optical response of an oriented spin (Sec.\,\ref{sec:response}) and derive the orbital moment of a vibronic doublet of $^3E$ (Sec.\,\ref{sec:3E}). We then compare the ZPL shift with the shift of the entire band using the first moment (Sec.\,\ref{sec:band}). Finally, we show that phonon-driven hops between the two orbital states of $^3E$ contribute to the homogeneous width of the ZPL without averaging its spin-orbit shift to zero (Sec.\,\ref{sec:hops}).

\begin{figure}[!t]
\includegraphics[width=\columnwidth]{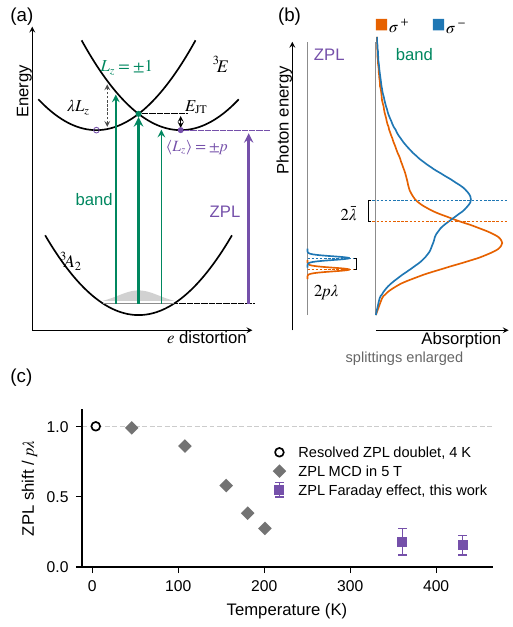}
\caption{Spin-orbit shift of the band and of the ZPL. (a)~Configuration-coordinate diagram along the $e$ distortion for a spin in $m_s=+1$. The distortion lowers one of the two orbitals of $^3E$: the lower potential sheet has its minimum (purple circles) $E_{\rm JT}$ below the point of zero distortion, where the two sheets touch; over the two coordinates of the $e$ distortion, the minimum forms a trough around that point. Band absorption (green) consists of vertical transitions from the zero-point distribution of $^3A_2$ (gray) to both sheets; at zero distortion the photon creates $e_\pm$, with $L_z=\pm1$. The ZPL (purple) ends on the lowest vibronic level, which spreads around the trough and has $\langle L_z\rangle=\pm p$. (b)~$\sigma^\pm$ absorption spectra of the ZPL and of the band against photon energy; the splittings are enlarged for visibility (the separation $2\bar\lambda$ is about $5\times10^{-4}$ of the band width). The ZPL components are $2p\lambda$ apart. In the band, the spin-orbit term admixes the two sheets at fixed distortion [dashed double arrow in (a)], so that $\sigma^+$ light is absorbed more on the lower and $\sigma^-$ light on the upper sheet\,\cite{Kemp1968}; the centers of gravity (dashed), not the maxima, are $2\bar\lambda$ apart. (c)~Spin-orbit shift of the ZPL against temperature, relative to its low-temperature value $p\lambda/h=5.33\pm0.03$\,GHz (circle)\,\cite{Batalov2009,Bassett2014}. Diamonds: orbital Zeeman shift of the ZPL in 5\,T from its magnetic circular dichroism per unit absorption\,\cite{Rogers2009}, from which we subtracted the part of the thermally polarized ground-state spin, relative to its value below 45\,K; the orbital Zeeman and the spin-orbit term share one reduction factor\,\cite{Ham1965}. Squares: this work, from $a_Z/\bar\lambda=0.030\pm0.013$ at 430\,K and the ratio $a_Z(430\,\mathrm K)/a_Z(360\,\mathrm K)$ of Sec.\,\ref{sec:zpl}, with $\bar\lambda$ of Ref.\,\cite{CompanionC}; the bars combine the range of the analysis variants with the uncertainty of $\bar\lambda$.}
\label{fig:band}
\end{figure}

\subsection{Optical response of an oriented spin}
\label{sec:response}
The $^3E$ excited state has spin $S=1$ and is orbitally twofold degenerate. Its two orbital states, $e_+$ and $e_-$, have the projections $L_z=+1$ and $-1$ (in units of $\hbar$) of the orbital angular momentum of the electrons on the NV symmetry axis $z$\,\cite{Doherty2011,Maze2011,Doherty2013}. The $^3A_2$ ground state is orbitally nondegenerate, so light that propagates along the axis with $\sigma^+$ ($\sigma^-$) polarization excites $e_+$ ($e_-$). The electric-dipole operator does not act on the spin, and optical transitions conserve $m_s$.

For a given $m_s$, the $\sigma^+$ and $\sigma^-$ transitions can therefore differ in energy only through a term of the $^3E$ Hamiltonian that contains both $L_z$ and $S_z$. Among the terms that conserve $m_s$, only the axial spin-orbit term $-\lambda L_zS_z$ has this form\,\cite{Batalov2009,Doherty2011,Maze2011}. Terms that mix spin states, such as the transverse spin-spin term, shift the $\sigma^\pm$ absorption only in second order. The transition energies are
\begin{equation}
\hbar\omega_\pm(m_s)=\hbar\omega_0\mp\lambda m_s\,,
\label{eq:shift}
\end{equation}
where $\hbar\omega_0$ is the transition energy without this term. For $m_s=+1$, $\sigma^+$ light is absorbed at lower and $\sigma^-$ light at higher photon energy [Fig.\,\ref{fig:setup}(c)]; for $m_s=-1$ the order is reversed, and for $m_s=0$ the two transitions coincide. The term thus splits $e_+$ and $e_-$ by $2\lambda$, as the axial part $l_zs_z$ of the fine-structure interaction splits the $m_l=\pm1$ states of an atomic $P$ state at fixed $m_s$.

Two quantities are used throughout the paper. The \emph{intrinsic spin-orbit energy} $\lambda$ is the matrix element of the spin-orbit interaction between the orbitals $e_\pm$ of the undistorted center\,\cite{Thiering2017}. The \emph{spin-orbit shift} of a spectral feature is half the separation of the centers of gravity of its $\sigma^+$ and $\sigma^-$ components; for an isolated line, this is the displacement of the line.

To first order in the probe field, each spin state $m_s$ contributes to the susceptibility in proportion to its population $\rho_{m_s}$, at the frequencies $\omega_\pm(m_s)$. The master equation that includes optical pumping, intersystem crossing, orbital hops, and spin relaxation is given in Appendix\,\ref{app:theory}. For a single optical line of half-width $\gamma$, the linear susceptibilities of the axial class for $\sigma^+$ and $\sigma^-$ light are therefore
\begin{equation}
\chi_\pm(\omega)\propto\sum_{m_s}\frac{\rho_{m_s}}{\omega_\pm(m_s)-\omega-i\gamma}\,,
\label{eq:twolevel}
\end{equation}
with the same strength for all terms, because the dipole operator does not act on the spin. Equation\,(\ref{eq:twolevel}) is the susceptibility of a homogeneously broadened two-level transition\,\cite{Boyd2008}. In a vibronic band, the absorption is spread over many vibronic transitions, and the line shape of the band differs from this form; the moment analysis of Sec.\,\ref{sec:band} holds for any line shape.

For $\lambda\ll\hbar\gamma$, the $\sigma^+$ and $\sigma^-$ lines overlap almost completely. Their susceptibilities differ by $\chi_+-\chi_-\simeq(2\lambda/\hbar)\SZ\,\partial\chi_0/\partial\omega$, where $\chi_0$ is the susceptibility without the spin-orbit term. The imaginary part of this difference is the circular dichroism, proportional to the derivative of the absorption line. The real part is the circular birefringence, which is proportional to the derivative of the dispersion curve and gives the rotation [Fig.\,\ref{fig:setup}(c)].

In \NV, the $\sigma^\pm$ absorption of each spin state is not a single line but a vibronic band (Sec.\,\ref{sec:spectra}). The proportionality to the orientation nevertheless remains, because it follows from symmetry and not from the line shape. Time reversal interchanges the two circular polarizations and reverses both the spin and the magnetic field. Neglecting the direct effect of the field on the optical transitions (Appendix\,\ref{app:theory}), we have $\chi_+^{(m_s)}=\chi_-^{(-m_s)}$, even in the presence of strain. The $m_s=0$ contribution thus cancels in the circular difference. For a weak probe, each spin state contributes in proportion to its population, $\chi_\pm=\sum_{m_s}\rho_{m_s}\chi_\pm^{(m_s)}$, and the orientation of Eq.\,(\ref{eq:orientation}) gives
\begin{equation}
\chi_+-\chi_-=\SZ\left[\chi_+^{(+1)}-\chi_-^{(+1)}\right]\,.
\label{eq:symmetry}
\end{equation}
For a weak probe the spin-odd susceptibility is therefore proportional to $\SZ$, even when the optical fine structure is unresolved. The orbital Zeeman contribution common to the two spin states cancels at fixed field. We neglect the small difference in their optical Zeeman corrections estimated in Appendix\,\ref{app:theory}.

It remains to find how far the spin-orbit term displaces the $\sigma^+$ and $\sigma^-$ absorption of this center when the lattice vibrates. Below we describe how the coupling to the lattice reduces the spin-orbit splitting of the individual vibronic levels (Sec.\,\ref{sec:3E}) and why the centers of gravity of the $\sigma^+$ and $\sigma^-$ bands nevertheless remain $2\lambda$ apart (Sec.\,\ref{sec:band}).

\subsection{Jahn-Teller effect and Ham reduction}
\label{sec:3E}
We first consider the orbital moment of the lowest vibronic doublet. At a fixed transverse distortion the orbital eigenstates can be chosen real in the absence of spin-orbit coupling. They then have zero axial orbital moment. When we include the motion of the nuclei, the electron retains a fraction $p$ of its orbital moment.

\emph{Static distortion.} The $^3E$ state is orbitally degenerate. Its energy is lowered by lattice distortions of lower symmetry, the Jahn-Teller effect\,\cite{Bersuker2006,Abtew2011}. In the $C_{3v}$ symmetry of the NV center, the distortions that split $^3E$ transform as the twofold degenerate representation $e$\,\cite{Maze2011,Doherty2011}. We describe such a distortion by its two-component amplitude $Q=(Q_x,Q_y)$, the displacement of the atoms next to the vacancy perpendicular to the NV axis [Fig.\,\ref{fig:band}(a)].

For a fixed distortion, the displaced atoms act on $^3E$ as a static crystal field perpendicular to the axis. This field splits $^3E$ into two real orbitals, $e_x$ and $e_y$, oriented parallel and perpendicular to the distortion. Each is an equal superposition of the orbitals $e_\pm$ of Sec.\,\ref{sec:response}, $e_x=(e_--e_+)/\sqrt2$ and $e_y=i(e_-+e_+)/\sqrt2$. The real orbitals therefore have $\langle L_z\rangle=0$: if the nuclei stayed at a fixed distortion, the spin-orbit term would be quenched in first order, as a static crystal field quenches the orbital angular momentum of transition-metal ions.

The energies of the two real orbitals, calculated with the nuclei held at the distortion $Q$, form two potential-energy sheets separated by $2\Delta$, with $\Delta=F_{\rm JT}|Q|$ and $F_{\rm JT}$ the linear Jahn-Teller coupling constant. We characterize the distortion by the energy $\Delta$ rather than by $Q$ because the spectra are recorded in energy. The lower sheet reaches its minimum at a finite distortion, an energy $E_{\rm JT}$ below the undistorted configuration\,\cite{Bersuker2006}, as Fig.\,\ref{fig:band}(a) shows. In first-principles calculations, the $e$ phonons that couple to $^3E$ are represented by one effective vibration, with $E_{\rm JT}=41.8$\,meV and a vibrational quantum $\hbar\omega_e=77.6$\,meV\,\cite{Thiering2017}. The same two-sheet picture follows from calculations with the full spectrum of $e$ phonons\,\cite{Razinkovas2021}.

\emph{Moving distortion.} The nuclei, however, do not stay at a fixed distortion. The $e$ distortion has two components and behaves as a two-dimensional oscillator, whose quanta carry a vibrational angular momentum $\ell=\pm1$ along the NV axis. The linear Jahn-Teller coupling changes the orbital state between $e_+$ and $e_-$ and at the same time changes $\ell$ by one unit, so that $L_z$ and $\ell$ are not conserved separately. A vibronic level of $^3E$ therefore contains both $e_+$ and $e_-$, each with a different vibrational state, and the electron has $\langle L_z\rangle=\pm p$ with $0<p<1$.

For this doublet the axial spin-orbit energy is $p\lambda$. The same orbital matrix element enters the axial spin-orbit and orbital Zeeman interactions, so the same Ham factor $p$ applies to both\,\cite{Ham1965,Ham1968}. Different vibronic doublets can have different reduction factors. For linear coupling to a single $e$ vibration, $p$ depends only on the ratio $E_{\rm JT}/\hbar\omega_e$\,\cite{Ham1968}.

The vibronic levels are labeled by the angular momentum that is conserved. A change of $L_z$ by two units, from $+1$ to $-1$ or back, comes with a change of $\ell$ by one unit, so the conserved quantity is the vibronic angular momentum $j=\ell+L_z/2$\,\cite{Bersuker2006}. The factor $1/2$ reflects the geometry of the two sheets. When the distortion turns by an angle $\phi$ about the axis, the orbital of the lower sheet turns by $\phi/2$ and therefore changes sign after a full turn of the distortion. As a result, $j$ takes half-integer values\,\cite{Ham1968,Bersuker2006}.

\emph{Earlier measurements.} Reduction factors of this kind were introduced to explain why spin-orbit and orbital Zeeman effects in the paramagnetic-resonance spectra of transition-metal ions, for example Fe$^{2+}$ in MgO, are weaker than expected from the free ions\,\cite{Ham1965}. In the optical spectra of color centers, the reduced and the unreduced energies can be measured in one spectrum: the ZPL terminates on the lowest vibronic levels and shows the reduced splitting, whereas the first moment of the band dichroism gives the unreduced one, as shown in Sec.\,\ref{sec:band}. In $F^+$ centers in CaO, the excited state is orbitally threefold degenerate. The magnetic circular dichroism of the band and of the ZPL gave spin-orbit constants of $-31$ and $-0.58\pm0.06$\,cm$^{-1}$, that is, a Ham factor of 0.02\,\cite{Kemp1968,CaO1971}. $R$ centers in KCl have trigonal symmetry and an orbitally degenerate ground state coupled to $e$ vibrations; for them, the same comparison yielded a reduction factor of about 0.3\,\cite{MerleDuval1968}.

\emph{Values for \NV.} The reduced value is known from the ZPL at liquid-helium temperature, which terminates on the lowest vibronic level of $^3E$. The $\sigma^+$ and $\sigma^-$ components of this ZPL are $2p\lambda$ apart, with $p\lambda/h=5.33\pm0.03$\,GHz\,\cite{Batalov2009,Bassett2014}. First-principles calculations give $\lambda/h=16$--27\,GHz, depending on the treatment of electron correlation, and $p=0.24$--0.30\,\cite{Thiering2017,Jin2025,Benedek2025}. We compare the ZPL shift with that of the whole band using spectra recorded at the same spin orientation (Sec.\,\ref{sec:band}).

\subsection{Spin-orbit shifts of the band and of the ZPL}
\label{sec:band}

\subsubsection{First-moment theorem}
The absorption band is 108\,THz wide. The circular components overlap so strongly that their maxima give a poor measure of the spin-orbit splitting. Instead, we compare their centers of gravity. For each polarization we take the mean photon energy weighted by the reduced absorption profile $\alpha_\pm(E)/E$.

The difference of the two means is proportional to the first moment of the circular dichroism. We weight $\Delta\alpha/E$ by the signed distance from the band center and integrate over photon energy. The two lobes in Fig.\,\ref{fig:spectra}(c) then contribute with the same sign.

By the first-moment theorem\,\cite{Henry1965}, the distance between the centers of gravity equals the spin-orbit splitting $2\lambda$ of the electronic excited state, for any coupling of the electron to the lattice, including the Jahn-Teller effect. The theorem holds under three conditions: the optical transition conserves the spin, the transition dipole does not depend on the $e$ distortion, and the integral covers the whole band and no other spin-dependent absorption. We summarize in Appendix\,\ref{app:theory} why it holds for \NV{} and test the third condition with the measured spectra below. The theorem was first applied to the circular dichroism of $F$ centers in CsBr and CsCl\,\cite{Margerie1964}. It gave spin-orbit splittings of about 330 and 300\,cm$^{-1}$, about half the separations of the band peaks that had been assigned to the spin-orbit levels\,\cite{Henry1965}.

The physical reason is the Franck-Condon principle\,\cite{Lax1952}: the nuclei do not move during the optical transition, so the center of gravity of the band is the mean energy of the state that the photon creates. A $\sigma^\pm$ photon excites the electron into $e_\pm$ with the nuclei at their ground-state positions, around zero distortion, where the two orbitals of $^3E$ are degenerate [green arrow in Fig.\,\ref{fig:band}(a)]. In this Franck-Condon state, the electron has the full orbital angular momentum $L_z=\pm1$, and the spin-orbit term contributes $\mp\lambda m_s$ to its energy, with no Ham factor. The later motion of the nuclei spreads the absorption over the band but does not move its center of gravity. In contrast, the Ham factor $p$ refers to a particular vibronic doublet, such as the one reached at the low-temperature ZPL.

The theorem does not require the individual lines of the band to move, and they hardly do. The simplest analog is an atomic $P$ state in a transverse electric field much larger than its fine structure. The field splits the state into two orbitals without orbital angular momentum. The spin-orbit term then moves $\sigma^\pm$ absorption strength between them instead of moving them. The centers of gravity therefore keep the separation of the free atom.

In the band, the Jahn-Teller distortion takes the place of the electric field [Figs.\,\ref{fig:band}(a) and \ref{fig:band}(b)]. A transition of the band is vertical: it reaches the lower or the upper sheet of $^3E$ at the distortion from which it starts. The two sheets lie on average 39\,THz (0.16\,eV) apart, more than 1000 times $\lambda$. The spin-orbit term therefore moves them only in second order in $\lambda$. For a spin in $m_s=+1$, it instead admixes a small $e_+$ component into the lower sheet and a small $e_-$ component into the upper sheet, of relative size $\lambda/\Delta\approx10^{-3}$. Light of $\sigma^+$ polarization, which excites $e_+$, is therefore absorbed slightly more on the lower sheet and slightly less on the upper sheet, and $\sigma^-$ light the other way round.

The lines stay in place, but at every distortion the centers of gravity of the $\sigma^+$ and $\sigma^-$ absorption move apart by exactly $2\lambda$\,\cite{Henry1965}. Totally symmetric vibrations shift both sheets together and leave this separation unchanged. The dichroism at a single wavelength is therefore small and depends on the shape of the band, whereas the separation of the centers of gravity does not.

\subsubsection{First moment of the measured band}
We denote the spin-orbit energy averaged over the initial nuclear configurations with their optical weights by $\bar\lambda$. For $m_s=+1$ the $\sigma^-$ centroid lies $2\bar\lambda$ above the $\sigma^+$ centroid. For $m_s=-1$ their order reverses. Summing over the spin populations using Eq.\,\eqref{eq:symmetry} gives
\begin{equation}
\int_{\rm band}\frac{\Delta\alpha(E)}{E}\,(E-\bar E)\,dE=2f\bar\lambda\SZ\int_{\rm band}\frac{\alpha(E)}{E}\,dE\,,
\label{eq:moment}
\end{equation}
where $f=3/8$ is the share of the axial class in the absorption of light along $[111]$ (Sec.\,\ref{sec:zpl}) and $\bar E$ is the center of gravity of $\alpha/E$.

We evaluate Eq.\,(\ref{eq:moment}) with the spectra of Fig.\,\ref{fig:spectra} over the measured range, from 1.59 to 2.95\,eV (780 to 421\,nm). The moment has an uncertainty of about 10\% from noise, the transfer of the calibration, and the variants of the analysis (Appendix\,\ref{app:checks}). The theorem requires the integral to cover the whole band, and two observations support the use of the measured range. First, the spin-orbit term only moves absorption strength between $\sigma^+$ and $\sigma^-$, so the positive and negative lobes of $\Delta\alpha/E$ have equal areas over the whole band. Over the measured range, their net area is $+2\%$ of the positive lobe. With the integral stopped at 2.6\,eV, it would be $-34\%$. Second, the rotation calculated from the ellipticity with the Kramers-Kronig relations agrees with the measured rotation (Sec.\,\ref{sec:kk}).
The part of the band above 2.6\,eV holds only 3\% of the absorption but contributes 30\% of the moment, because the moment weights the dichroism with its distance from the center of the band.

\subsubsection{Spin-orbit shift of the zero-phonon line}
\label{sec:zpltheory}
The ZPL, in contrast, shows the reduced spin-orbit energy. At liquid-helium temperature, it terminates on the lowest vibronic level and is shifted by $p\lambda$, so that the ratio of its shift to that of the band is the Ham factor (Sec.\,\ref{sec:3E}). At 430\,K, we obtain this ratio directly from our spectra, with the shift of the ZPL from the fit of Eq.\,(\ref{eq:zplfit}) and that of the band from the first moment:
\begin{equation}
a_Z/\bar\lambda=0.030\pm0.013\,,
\label{eq:aZratio}
\end{equation}
where the uncertainty is determined in the same way as that of $r_Z$ (Appendix\,\ref{app:vibronic}). The spin orientation cancels in this ratio. With $\bar\lambda$ of Ref.\,\cite{CompanionC} (Appendix\,\ref{app:checks}), the ZPL at 430\,K retains a fraction $a_Z/(p\lambda)=0.15\pm0.07$ of its low-temperature shift [Fig.\,\ref{fig:band}(c)].

The two ratios refer to different parts of the spectrum. In the 630--650\,nm interval we obtain $a_{\rm SB}/\bar\lambda=0.50$. The ZPL shift is 6\% of this local shift and hence 3\% of the band shift.

We compare this reduction with the temperature dependence of the orbital magnetic moment. We can make this comparison because the orbital Zeeman and axial spin-orbit interactions involve the same matrix element of $L_z$ (Sec.\,\ref{sec:3E}). The ZPL magnetic circular dichroism per unit absorption was measured at 5\,T up to 200\,K\,\cite{Rogers2009}. It contains a contribution of the thermally polarized ground-state spin, which we determine from the temperature dependence below 45\,K and subtract. At 200\,K, the remaining orbital part is about 0.3 of its value below 45\,K. Our values at 360 and 430\,K are consistent with a continuation of this decrease [Fig.\,\ref{fig:band}(c)]. Between these two temperatures, the ratio $a_Z(430\,\mathrm K)/a_Z(360\,\mathrm K)=0.9\pm0.2$ shows no further change within its uncertainty.

The first-moment theorem holds for each initial vibrational level of $^3A_2$ (Appendix\,\ref{app:theory}), but it does not fix how the moment is distributed between the ZPL and the sideband. At low temperature the ZPL shift is $p\lambda$. On warming, low-energy $e$ phonons populate excited vibrational levels of $^3A_2$. Zero-phonon transitions from these levels fall within the width of the ZPL but end on excited vibronic levels of $^3E$, whose reduction factors differ from $p$\,\cite{Sakamoto1985}. If these unresolved transitions have smaller shifts, their increasing weight can lower the effective ZPL shift. We test this interpretation with two observations. First, the decrease begins at low temperature. At 155\,K, the orbital contribution to the MCD per unit absorption has fallen to about 0.6 of its low-temperature value [Fig.\,\ref{fig:band}(c)]. At this temperature, the doubly degenerate $e$ vibration of $^3A_2$, at 63\,meV\,\cite{Razinkovas2021}, carries at least one quantum in either component with a probability of only about 2\%, and lower-energy modes have larger thermal populations. These low-energy $e$ phonons also broaden the ZPL: below 100\,K, two-phonon Raman scattering by them transfers the electron between the orbital branches of $^3E$ at a rate that grows as $T^5$\,\cite{Fu2009}. Second, the anti-Stokes and Stokes shifts agree within the fit uncertainty (Sec.\,\ref{sec:zpl}). Absorption from thermally populated levels thus still carries a substantial spin dependence in the sideband, as expected from the first moment summed over all final states.

\begin{figure}[!t]
\includegraphics[width=\columnwidth]{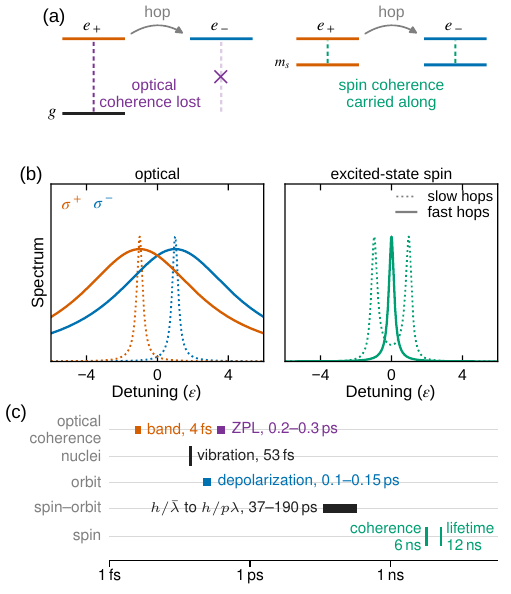}
\caption{Orbital hops act differently on optical and spin coherences. (a)~An optical coherence links the orbitally nondegenerate ground state $g$ with one orbital branch $e_\pm$ of $^3E$; a hop to the other branch emits or absorbs a phonon and destroys the coherence. A spin coherence between two spin sublevels of $^3E$ moves to the other branch intact. (b)~Two-branch model of Appendix\,\ref{app:vibronic} with slow (dotted) and fast (solid) hops; spectra normalized to their maxima. Left: the $\sigma^\pm$ optical components at $\mp\epsilon$ broaden but stay in place. Right: the excited-state spin resonance, split by $2\epsilon$ for slow hops, merges into one narrow line. (c)~Time scales near room temperature. Optical coherence: decay time in the band, $\hbar/W$ for the rms width $W$ of the band, and at the ZPL, $1/(\pi\Delta\nu)$ for its homogeneous width $\Delta\nu$\,\cite{Fu2009,Liu2021}. Nuclei: period of the effective $e$ vibration of $^3E$\,\cite{Thiering2017}. Orbit: decay time of the orbital polarization after excitation\,\cite{Ulbricht2016}. Spin-orbit: time needed to resolve a spin-orbit energy, from $h/\bar\lambda$ for the intrinsic energy to $h/p\lambda$ for the lowest vibronic level. Spin: coherence time\,\cite{Fuchs2012} and lifetime of the excited-state spin. Bars: ranges; lines: single values.}
\label{fig:hops}
\end{figure}

\subsection{Phonon-driven orbital hopping}
\label{sec:hops}
A different explanation for the decrease of the zero-phonon dichroism, motional averaging, was proposed in Ref.\,\cite{Rogers2009}. In $^3E$, phonons drive the electron back and forth between the two orbital branches $e_+$ and $e_-$, and the spin-orbit term shifts these branches in opposite directions. If the optical phase survived each hop, rapid exchange between equally populated branches would average the two shifts to zero. Such averaging is established for the spin resonance of $^3E$: the spin-orbit fine structure resolved at low temperature merges into a single line at room temperature\,\cite{Fuchs2008,Neumann2009,Rogers2009,Happacher2023}.

Below 100\,K the rate of population transfer between the two orbital branches and the homogeneous ZPL width both grow approximately as $T^5$\,\cite{Fu2009}. Their similar temperature dependence indicates that orbital hops contribute to the optical width. Near room temperature a homogeneous width of about 1\,THz, extrapolated from measurements up to 140\,K\,\cite{Liu2021}, corresponds to an optical coherence time of about 0.3\,ps. In pump-probe measurements the orbital polarization decays in 0.1--0.15\,ps\,\cite{Ulbricht2016}.

Both times are short compared with $h/(p\lambda)\approx190$\,ps. Yet the ZPL at 430\,K retains about 15\% of its low-temperature shift (Sec.\,\ref{sec:zpltheory}). To see why rapid hops need not average this shift to zero, we compare a spin coherence with an optical coherence [Fig.\,\ref{fig:hops}(a)].

A spin coherence of $^3E$ connects two spin sublevels of the same orbital branch. The electron hops to the other branch without changing its spin. Both sublevels move together, and the phonon emitted or absorbed in the hop is the same for both. The coherence therefore survives the hop and precesses alternately at the frequencies of the two branches. Hops faster than the difference of these frequencies leave only the mean frequency, and the spin resonance narrows to a single line [Fig.\,\ref{fig:hops}(b), right].

An optical coherence connects the orbitally nondegenerate ground state with one orbital branch of $^3E$. In the two-branch model a hop moves only the excited state to the other branch and emits or absorbs a phonon. The lattice then differs between the excited and the ground state: the phonon records the hop, and the coherence is lost. Each circular component therefore broadens without a change of its center frequency in this model [Fig.\,\ref{fig:hops}(b), left].

The same distinction exists in alkali vapors. Spin-exchange collisions move atoms between hyperfine levels that precess in opposite directions but conserve the spin, so that fast collisions narrow the magnetic resonance to the mean frequency\,\cite{HapperTang1973}. Collisions with a buffer gas instead interrupt the optical coherence. They broaden and shift each D line, equally for $\sigma^+$ and $\sigma^-$ light, but do not merge the D1 and D2 lines into one\,\cite{Allard1982}.

Figure\,\ref{fig:hops}(c) compares the time scales of the optical and spin responses with those of lattice motion.

The band consists of many transitions with different energies. Their standard deviation, obtained from the measured absorption spectrum [Fig.\,\ref{fig:spectra}(a)] with each photon energy weighted by $\alpha/E$, is $W\approx0.18$\,eV. Transitions that differ in energy by $W$ acquire a relative phase of one radian within $\hbar/W\approx4$\,fs, and a coherent superposition of them dephases in this time.
The period of the effective $e$ vibration of $^3E$ is $2\pi/\omega_e=53$\,fs, with $\hbar\omega_e=77.6$\,meV from first-principles calculations\,\cite{Thiering2017}. Both the optical coherence time of the ZPL and the orbital polarization decay time are much shorter than the spin-orbit periods $h/\bar\lambda\approx37$\,ps and $h/(p\lambda)\approx190$\,ps.

Only the spin coherence of $^3E$ lasts longer than these spin-orbit periods. Its coherence time, about 6\,ns\,\cite{Fuchs2012}, is the time over which a superposition of excited-state spin sublevels keeps a defined phase. It is shorter than the excited-state lifetime of about 12\,ns\,\cite{Doherty2013}, the time after which the electron returns to the ground state.

The first moment of the band depends on the state created at absorption, before the nuclei move\,\cite{Lax1952}. Since the ground state $^3A_2$ is an orbital singlet, the optical transition at the symmetric configuration creates the orbitals $e_\pm$ with $L_z=\pm1$. The band shift is therefore $\bar\lambda$ (Sec.\,\ref{sec:band}).

In the two-branch model an orbital hop interrupts the optical coherence but can preserve an excited-state spin coherence. Thus the same orbital motion broadens each circular component of the ZPL and averages the excited-state spin resonance.

\section{Implications for room-temperature light-spin interfaces}
\label{sec:interface}
\begin{figure*}[!tp]
\includegraphics[width=\textwidth]{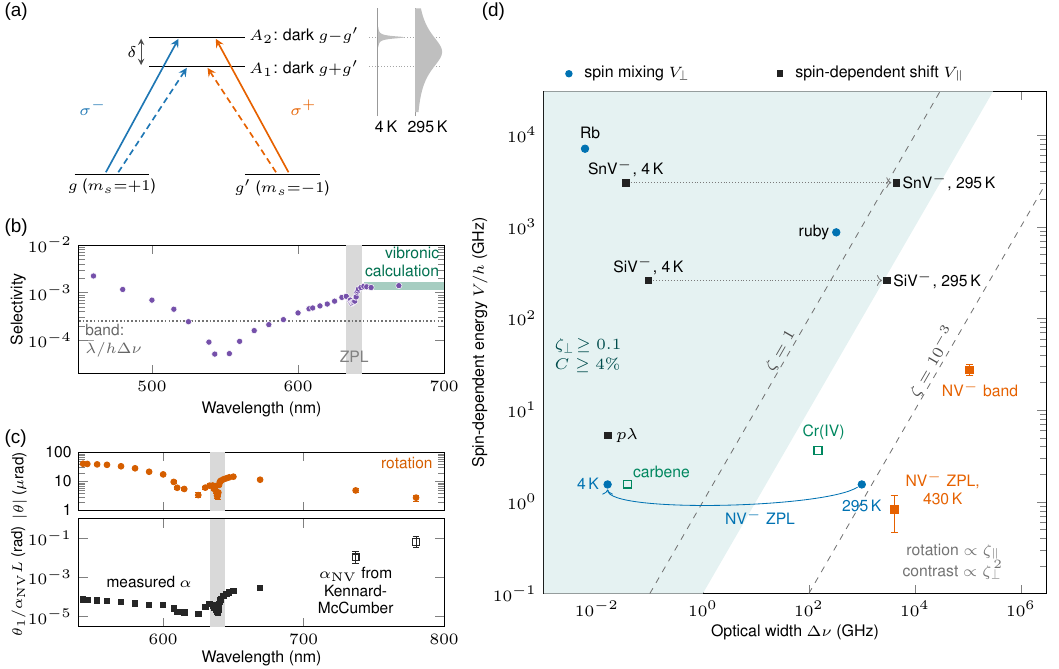}
\caption{Light-spin interfaces. (a)~$\Lambda$ system between $m_s=+1$ ($g$) and $m_s=-1$ ($g'$) of \NV. $\sigma^-$ light from $g$ and $\sigma^+$ light from $g'$ reach two configurations of $^3E$ with the same spin-orbit energy. The transverse spin-spin term $V_\perp$ mixes them into the levels $A_2$ (solid arrows) and $A_1$ (dashed arrows), split by $\delta\approx3$\,GHz. For equal optical couplings, the two levels have different dark states, each the bright state of the other. Right: homogeneous line profile at 4\,K, which resolves $A_2$, and at 295\,K, which covers both levels. (b)~Circular selectivity $|\alpha_--\alpha_+|/(\alpha_-+\alpha_+)$ of fully oriented \NV{} centers of the axial class at 430\,K, a local measure of the response associated with $\zeta_\parallel$, from the ellipticity and absorption measured at 2.2\,W and scaled to full orientation with $\bar\lambda$ of Ref.\,\cite{CompanionC}. Statistical uncertainties are 5--10\%; points within two standard deviations of zero are omitted. Dotted line: $\bar\lambda/h\Delta\nu$ of the band; a fully circular transition has unit selectivity. Green: anti-Stokes selectivity calculated to first order in the spin-orbit interaction, with the Jahn-Teller parameters of Ref.\,\cite{Thiering2017} and symmetric vibrations\,\cite{Kehayias2013,Huxter2013} fitted to the absorption alone (band: uncertainty of $\Delta$). Gray: ZPL. (c)~Anti-Stokes side of the band at 2.2\,W. Top: rotation, on the scale of Fig.\,\ref{fig:spectra}. Bottom: figure of merit $|\theta_1|/d$ with $d=\alpha_{\rm NV}L$, the rotation for full orientation per unit optical depth of \NV, with the measured absorption (filled) and, at 737 and 780\,nm, where the measured attenuation exceeds the estimated NV absorption, with the \NV{} absorption from the Kennard-McCumber relation at 430\,K (open; bars, emission ratio 0.5--2, Appendix\,\ref{app:interface}). (d)~Spin-dependent energy $V$ against the optical width $\Delta\nu$ for the systems of Table\,\ref{tab:systems}. Circles: spin-mixing energies $V_\perp$; squares: spin-diagonal energies $V_\parallel$, which shift a transition without mixing the spin states. \NV{} ZPL (blue): transverse spin-spin term at 4 and 295\,K, with an arrow for cooling, and $p\lambda$ at 4\,K. Black squares: excited-state spin-orbit splittings of SiV$^-$ and SnV$^-$ with the lifetime-limited width at 4\,K and the optical width at 295\,K, with dotted arrows for warming. Green open squares: molecular spins, a single carbene molecule at 4.5\,K\,\cite{Roggors2026} and an ensemble of Cr(IV) molecules at 4\,K\,\cite{Bayliss2020}. Orange: this work at 430\,K, the band with $\bar\lambda$ of Ref.\,\cite{CompanionC} and the ZPL with $a_Z=0.030\bar\lambda$. Dashed lines: constant $\zeta$. Shaded: $\zeta_\perp\ge0.1$, for spin-mixing energies (circles); $C$ is the maximum contrast $C_{\rm D}^{\max}$ of a dark resonance for the pair in (a), 3.8\% at the boundary [Eq.\,(\ref{eq:cmax})]. Gray: for overlapping transitions, the Faraday rotation is first order in $\zeta_\parallel$ and the contrast second order in $\zeta_\perp$.}
\label{fig:interface}
\end{figure*}

For fully oriented \NV{} centers of the axial class, the circular selectivity $|\alpha_--\alpha_+|/(\alpha_-+\alpha_+)$, the fraction by which the absorption differs between $\sigma^-$ and $\sigma^+$ light, is of order $10^{-4}$ in the band [Fig.\,\ref{fig:interface}(b)], whereas an isolated transition driven by just one circular polarization has unit selectivity. We explain this small value with the results of Sec.\,\ref{sec:origin}. The band is shifted by the intrinsic spin-orbit energy, but it is 108\,THz wide. The ZPL is 28 times narrower, but at 430\,K it is shifted by only 3\% as much as the band. In each case, the spin-dependent part of the optical response is set by one ratio, a spin-dependent energy of the excited state divided by an optical width.

The same ratio governs alkali vapors. Their Faraday rotation and vector light shift fall relative to the scalar light shift once the detuning exceeds the excited-state fine structure\,\cite{Happer1972,Deutsch2010}. A buffer gas of a few amagat broadens the D lines to tens of gigahertz\,\cite{Allard1982}. Optical pumping and Faraday readout still work, because the 7\,THz fine structure of Rb remains resolved\,\cite{Happer1972}.

We define this ratio in Sec.\,\ref{sec:zeta} and use it to assess dispersive interfaces in Sec.\,\ref{sec:readout} and coherent interfaces in Sec.\,\ref{sec:coherent}. In Sec.\,\ref{sec:design} we compare various spin systems with it. By the first-moment theorem, the band shift does not depend on the thermal population of the vibrational levels. Results for the band therefore also apply near room temperature. The ZPL shift and the anti-Stokes absorption depend on temperature and are given at 430\,K.

\subsection{Spin-dependent energies and optical widths}
\label{sec:zeta}
\subsubsection{Definition of \texorpdfstring{$\zeta$}{zeta}}
We distinguish two effects of spin-dependent interactions in $^3E$. In the spin basis selected by the ground-state Hamiltonian, a \emph{spin-diagonal} energy $V_\parallel$ shifts a transition without mixing spin states. For spin quantized along the NV axis, the spin-orbit term $-\bar\lambda L_zS_z$ shifts the two circular transitions in opposite directions. A \emph{spin-mixing} matrix element $V_\perp$ couples excited configurations reached from different ground spin states. For the pair in Fig.\,\ref{fig:interface}(a), the transverse spin-spin interaction gives $|V_\perp|/h=1.55$\,GHz\,\cite{Batalov2009,Doherty2011}. Which matrix elements contribute depends on the spin states and the optical polarizations.
We write $V$ where a statement holds for both kinds.

During a time $t$, an energy shift $V_\parallel$ changes the phase of an optical amplitude by $V_\parallel t/\hbar$. To first order, the amplitude for transfer between the two excited configurations is of magnitude $|V_\perp|t/\hbar$. For a Lorentzian line of full width $\Delta\nu$, the optical coherence decays in a time $1/(\pi\Delta\nu)$. We therefore compare each energy with the optical width:
\begin{equation}
\zeta=\frac{V}{h\,\Delta\nu}\,.
\label{eq:zeta}
\end{equation}
We write $\zeta_\parallel$ and $\zeta_\perp$ for the ratios formed with $|V_\parallel|$ and $|V_\perp|$, respectively. For coherent excitation of a single center we use the homogeneous full width. For the vibronic band we use the width of the absorption envelope to estimate the size of the dispersive response.

\subsubsection{Dispersive response}
Optical rotation arises when oriented spins give $\sigma^+$ and $\sigma^-$ light different refractive indices. In $^3E$, $\sigma^\pm$ light reaches the orbital states with $L_z=\pm1$ and leaves the spin unchanged. For an \NV{} center in $m_s=+1$, the spin-orbit term $-\bar\lambda L_zS_z$ therefore lowers the $\sigma^+$ transition energy and raises the $\sigma^-$ transition energy [Fig.\,\ref{fig:band}(b)]; for $m_s=-1$ the shifts reverse. For strongly overlapping lines the resulting difference in the two optical responses is first order in $\zeta_\parallel$.

The vector light shift is the converse effect: circularly polarized light shifts the ground-state sublevels by an amount that contains a part odd in $S_z$. It arises from the same polarizability difference that rotates the polarization. It acts as a magnetic field along the propagation direction: it splits $m_s=+1$ and $-1$ and reverses sign with the helicity\,\cite{HapperMathur1967}. Relative to the scalar light shift, which moves all sublevels together, it is of first order in $\zeta_\parallel$.

We compare the circular selectivity for full orientation in two regions [Fig.\,\ref{fig:interface}(b)]. From 500 to 620\,nm it is of order $\bar\lambda/(h\Delta\nu)\sim10^{-4}$, where $\Delta\nu=108$\,THz is the width of the band. On the anti-Stokes side, at 645--669\,nm, it rises to about $1.3\times10^{-3}$. Here absorption from thermally excited vibrational levels favors the lower Jahn-Teller sheet [Fig.\,\ref{fig:band}(a)]. Because the spin-orbit interaction mixes the two sheets, the relative strengths of the two circular transitions also change.
To estimate this contribution, we use the rms separation of the two sheets over the zero-point motion, $2\Delta\simeq2(2E_{\rm JT}\hbar\omega_e)^{1/2}=0.16$\,eV\,\cite{Bersuker2006}, with the parameters of Sec.\,\ref{sec:3E}. The corresponding selectivity, $\bar\lambda/\Delta=(1.4\pm0.3)\times10^{-3}$, is consistent with the measured $1.3\times10^{-3}$. The uncertainty includes those of $\Delta$ (20\%) and $\bar\lambda$ (15\%).

Near room temperature the spin-dependent energies are small compared with the optical widths. Faraday rotation and the vector light shift remain observable because both are first order in $\zeta_\parallel$. For the overlapping transitions considered next, the contrast of a dark resonance is second order in $\zeta_\perp$.

\subsubsection{Dark resonances}
EIT and coherent population trapping need a dark state: a superposition of two ground spin states $g$ and $g'$ whose excitation amplitudes to a common excited level cancel\,\cite{Fleischhauer2005}. In \NV{} we take $g$ ($m_s=+1$) and $g'$ ($m_s=-1$), driven by the $\sigma^-$ and $\sigma^+$ components of linearly polarized light [Fig.\,\ref{fig:interface}(a)]. The light does not change the spin. The state $g$ is therefore excited to the state $|a\rangle$ of $^3E$, with $L_z=-1$ and $S_z=+1$, and $g'$ to the state $|b\rangle$, with $L_z=+1$ and $S_z=-1$. We call $|a\rangle$ and $|b\rangle$ the two spin-orbital configurations. The two configurations have the same axial spin-orbit energy ($L_zS_z=-1$). Without a term that flips spin and orbit together, the two transitions share no level, and there is no dark state.

The transverse spin-spin term $V_\perp$ is such a term. In the absence of strain and magnetic field it conserves $L_z+S_z=0$ and mixes the degenerate configurations completely into $A_2\propto|a\rangle+|b\rangle$ and $A_1\propto|a\rangle-|b\rangle$, in the phase convention of Ref.\,\cite{Doherty2011}, split by $\delta=2|V_\perp|/h\approx3$\,GHz\,\cite{Batalov2009,Doherty2011}. Because the two levels contain $|b\rangle$ with opposite signs, their dark states differ: for a fixed axis of polarization, $(|g\rangle-|g'\rangle)/\sqrt2$ is dark for $A_2$ and $(|g\rangle+|g'\rangle)/\sqrt2$ for $A_1$. Each is the bright state of the other level. A dark state therefore exists only if the light resolves $A_2$ from $A_1$.

At 4\,K this condition is met. The homogeneous ZPL width, 16\,MHz\,\cite{Fu2009}, is much smaller than $\delta$, and light tuned to $A_2$ drives a $\Lambda$ system with a dark state. Such $\Lambda$ systems gave coherent population trapping of single \NV{} spins\,\cite{Santori2006} and spin-photon entanglement\,\cite{Togan2010}. At 295\,K it is not. The homogeneous width, extrapolated from measurements up to 140\,K, is about 1\,THz\,\cite{Liu2021}, about 300 times $\delta$, and $\zeta_\perp\approx1.5\times10^{-3}$. Our ZPL width at 295\,K, 3.2\,THz, includes inhomogeneous broadening and therefore bounds the homogeneous width from above (Appendix\,\ref{app:vibronic}), so that $\zeta_\perp\ge5\times10^{-4}$. The light then excites both levels nearly equally, and no superposition of $g$ and $g'$ is dark.

At 295\,K the optical coherence lasts about $1/(\pi\Delta\nu)\approx0.3$\,ps. The characteristic mixing time $\hbar/|V_\perp|$ is about 0.1\,ns. The Raman amplitude is therefore small, of first order in $\zeta_\perp$ (Appendix\,\ref{app:interface}). The two fields first create a coherence between $g$ and $g'$ and then probe it through the same transitions. The fractional change in absorption is thus second order in $\zeta_\perp$.

Two properties determine how differently the light excites the two ground-state superpositions: the degree of spin mixing and the separation of the mixed levels relative to their width. For the degenerate configurations in our model the mixing is complete and $\delta/\Delta\nu=2\zeta_\perp$. A similar cancellation occurs in alkali atoms. The spin-flip Raman amplitudes through $P_{1/2}$ and $P_{3/2}$ have opposite signs and nearly cancel at detunings large compared with the fine-structure splitting\,\cite{Cline1994}.

\subsubsection{Three regimes}
For the pair of mixed levels in Fig.\,\ref{fig:interface}(a), we distinguish three regimes in Fig.\,\ref{fig:interface}(d), with the criterion $\zeta=\zeta_\perp$. For $\zeta<0.1$, both superpositions absorb at nearly the same rate, and the maximum contrast of a dark resonance, Eq.\,(\ref{eq:cmax}), is below 4\%. For $0.1<\zeta<1$, this contrast lies between about 4\% and 80\%. For $\zeta>1$, the two transitions are resolved, and one can address a single $\Lambda$ system\,\cite{Togan2010}. The boundaries at 0.1 and 1 mark gradual changes in contrast.
Temperature moves a center between the regimes. The \NV{} ZPL lies in the third regime at 4\,K and in the first at room temperature [arrow in Fig.\,\ref{fig:interface}(d)]. At low temperatures its homogeneous width grows approximately as $T^5$\,\cite{Fu2009}, and the EIT contrast in Ref.\,\cite{Acosta2013} becomes small at an estimated local temperature near 40\,K. At this temperature we find $\zeta_\perp\sim0.1$ for the spin states used in that experiment (Sec.\,\ref{sec:coherent}).

\subsection{Dispersive readout and light shifts}
\label{sec:readout}
In a Faraday readout, the orientation $\SZ$ is obtained from the measured rotation $\theta=\theta_1\SZ$. Here $\theta_1$ is the rotation for full orientation, with all centers of the axial class in $m_s=+1$. The best probe wavelength depends on what limits the measurement. If the number of incident probe photons is fixed, the information about $\SZ$ per detected photon is proportional to $\theta_1^2$ (Appendix\,\ref{app:interface}). The best wavelength is then the one with the largest $\theta_1^2\mathcal T$, where $\mathcal T$ is the fraction reaching the detector at equal detection efficiency\,\cite{Budker2007}. If instead the probe light changes the spin state, the best wavelength is the one with the most information per photon absorbed by \NV, because each such photon can reorient a spin by optical pumping. If the rotations add over multiple passes, other losses are negligible, and we hold the total \NV{} optical depth fixed, this information is proportional to $(\theta_1/d)^2$, where $d=\alpha_{\rm NV}L$ is the optical depth of \NV{} for one pass (Appendix\,\ref{app:interface}).
For the second case we use $|\theta_1|/d$, the rotation per unit optical depth of \NV, as the figure of merit. It does not depend on the thickness of the diamond or on the density of the centers.

On the low-energy (anti-Stokes) side of the ZPL, absorption requires thermally excited vibrations, whereas the refractive index depends on transitions throughout the band. Between 669 and 780\,nm the measured rotation falls by a factor of about four. Over the same interval we estimate a decrease by a factor of about 900 in \NV{} absorption from thermal detailed balance (Appendix\,\ref{app:interface}). The rotation per unit optical depth then increases by a factor of about 230 [Fig.\,\ref{fig:interface}(c)].

Relative to the band maximum, $|\theta_1|/d$ increases from $7\times10^{-5}$ to $0.065$\,rad, a factor of about 900 for the estimated \NV{} absorption. Other losses limit the number of passes. If we attribute all the measured attenuation at 780\,nm to \NV{} (0.07 instead of 0.003\,cm$^{-1}$), the ratio to the band maximum is about 40.

The vector light shift of Sec.\,\ref{sec:zeta} can be calculated from the same rotation. Both effects are proportional to the difference between the polarizabilities of an \NV{} center for $\sigma^+$ and $\sigma^-$ light, and this difference can be eliminated (Appendix\,\ref{app:interface}). Let $h\nu_{\rm LS}$ be the energy of $m_s=+1$ minus that of $m_s=-1$, caused by the light. For $\sigma^-$ light with a photon flux $\Phi$ along the NV axis,
\begin{equation}
\nu_{\rm LS}=\frac{\Phi\,\theta_1}{\pi N_{\rm ax}L}\,,
\label{eq:duality}
\end{equation}
where $N_{\rm ax}$ is the density of centers of the axial class. For $\sigma^+$ light, $\nu_{\rm LS}$ has the opposite sign.

The wavelength dependence given by Eq.\,(\ref{eq:duality}) agrees with a published measurement. At a fixed intensity, our rotation spectrum gives a splitting $1.7\pm0.5$ times larger at 737 than at 780\,nm. A spin-echo experiment on an \NV{} ensemble at room temperature found a factor of 1.6 between 730 and 785\,nm\,\cite{Kalhor2022}. We measured at 430\,K, but the temperature has little effect on this comparison: our rotation at 737\,nm changes by only 2\% between 360 and 430\,K.

\begin{table*}[t]
\caption{Energy scales and widths in Fig.\,\ref{fig:interface}(d). Type: \emph{mixing}, the energy separates excited eigenstates that each contain both ground spin states, so that a $\Lambda$ system forms when the light resolves them; \emph{diagonal}, the energy shifts states of definite spin. For \NV{} we give the indicated matrix element or shift. Other entries are characteristic splittings. Widths are natural for Rb, lifetime-limited for SiV$^-$ and SnV$^-$ at 4\,K, homogeneous for the carbene and the \NV{} ZPL at 4 and 295\,K, inhomogeneous for the Cr(IV) ensemble, and observed line or band widths otherwise. The SiV$^-$ and SnV$^-$ splittings are low-temperature values. The two points of this work at 430\,K in Fig.\,\ref{fig:interface}(d) use $\bar\lambda$ of Ref.\,\cite{CompanionC}.}
\label{tab:systems}
\begin{ruledtabular}
\begin{tabular}{lllllll}
System & Energy scale & Type & $V/h$ & $\Delta\nu$ & $\zeta$ & Ref.\\
\hline
Rb, D lines & fine structure of $5P$ & mixing & 7.1\,THz & 6\,MHz & $10^6$ & \cite{Steck}\\
\NV{} ZPL, 4\,K & spin-spin mixing & mixing & 1.55\,GHz & 16\,MHz & 100 & \cite{Doherty2011,Fu2009}\\
\NV{} ZPL, 4\,K & spin-orbit shift $p\lambda$ & diagonal & 5.3\,GHz & 16\,MHz & 330 & \cite{Batalov2009,Fu2009}\\
ruby, $R$ lines & splitting of the $R$ lines & mixing & 870\,GHz & 330\,GHz & 2.6 & \cite{Kolesov2005}\\
SiV$^-$, 4\,K & spin-orbit splitting of $E_u$ & diagonal & 260\,GHz & 0.1\,GHz & $3\times10^3$ & \cite{Hepp2014,Jahnke2015}\\
SiV$^-$, 295\,K & spin-orbit splitting of $E_u$ & diagonal & 260\,GHz & 3\,THz & 0.09 & \cite{Hepp2014,Jahnke2015}\\
SnV$^-$, 4\,K & spin-orbit splitting of $E_u$ & diagonal & 3.0\,THz & 35\,MHz & $9\times10^4$ & \cite{Gorlitz2020,Trusheim2020}\\
SnV$^-$, 295\,K & spin-orbit splitting of $E_u$ & diagonal & 3.0\,THz & 2--5\,THz & 0.6--1.5 & \cite{Gorlitz2020}\\
\NV{} ZPL, 295\,K & spin-spin mixing & mixing & 1.55\,GHz & 1\,THz & $1.5\times10^{-3}$ & \cite{Doherty2011,Liu2021}\\
carbene, 4.5\,K & spin-selective splitting & diagonal & 1.555\,GHz & 38\,MHz & 41 & \cite{Roggors2026}\\
Cr(IV), 4\,K & ground-state splitting & diagonal & 3.6\,GHz & 150\,GHz & 0.024 & \cite{Bayliss2020}\\
\end{tabular}
\end{ruledtabular}
\end{table*}

\subsection{Dark resonances in diamond}
\label{sec:coherent}

For the pair of transitions in Fig.\,\ref{fig:interface}(a), two orthogonal ground-state superpositions are excited at different rates. Through optical pumping, the centers accumulate in the superposition with the lower rate, and the absorption decreases. For equal, weak optical couplings and optical pumping fast compared with spin decoherence, we obtain the maximum fractional decrease in absorption (Appendix\,\ref{app:interface}),
\begin{equation}
C_{\rm D}^{\max}=\frac{4\zeta_\perp^2}{1+4\zeta_\perp^2}\,.
\label{eq:cmax}
\end{equation}
The maximum occurs at an angular detuning $[(V_\perp/\hbar)^2+(\pi\Delta\nu)^2]^{1/2}$ from the midpoint of the two levels. For $\zeta_\perp=0.1$ it is 3.8\%. For the $m_s=\pm1$ pair in Fig.\,\ref{fig:interface}(a), $|V_\perp|/h=1.55$\,GHz and a homogeneous full width of 1\,THz at 295\,K give $C_{\rm D}^{\max}=9.6\times10^{-6}$ in this model.

Optical EIT in \NV{} has been observed at low temperature: at 15\,K near the anticrossing of the ground-state levels $m_s=0$ and $-1$ at about 0.1\,T\,\cite{Hemmer2001}, and in an ensemble at zero field\,\cite{Acosta2013}. In the latter experiment the contrast became negligible at a cold-finger temperature of about 30\,K. The authors obtained better agreement with their model by assuming that the illuminated region was 7\,K warmer (Fig.~S3 of Ref.\,\cite{Acosta2013}). The $\Lambda$ system connected the ground levels $m_s=0$ and $|m_s|=1$. Optical transitions conserve the spin, so the common excited level must contain both spin states. Transverse strain of about 15\,GHz brought the excited level $E_x$ close to anticrossings with other levels of $^3E$\,\cite{Acosta2013}. Near these anticrossings, transverse terms of $^3E$ that couple $m_s=0$ with $|m_s|=1$ mix the spin projections. Their matrix elements are of order $h\times0.1$\,GHz\,\cite{Batalov2009,Doherty2011}, about ten times smaller than $|V_\perp|=h\times1.55$\,GHz, which couples $m_s=+1$ with $-1$ [Fig.\,\ref{fig:interface}(a)]. Near 40\,K the homogeneous width reaches about 1\,GHz\,\cite{Fu2009}, and $\zeta_\perp$ falls to about 0.1. At low optical power, the pumping rate also limits the contrast\,\cite{Acosta2013}. Once the lines overlap strongly, the maximum contrast in Eq.\,(\ref{eq:cmax}) falls as the inverse square of the homogeneous width at fixed mixing energy. In the nine-level calculation of Ref.\,\cite{Acosta2013}, increasing the Rabi frequency from $2\pi\times7.8$ to $2\pi\times100$\,MHz extended the calculated temperature range by about 10\,K.

\subsection{Spectral resolution and spin mixing}
\label{sec:design}
A spin-diagonal energy $V_\parallel$ can produce Faraday rotation without mixing the spin states. For a dark resonance, the two ground states also need a common optical transition. Table\,\ref{tab:systems} distinguishes the two kinds of energy in Fig.\,\ref{fig:interface}(d).

Spin-dependent transitions are resolved in certain systems. In ruby at room temperature, the $R$ lines are split by 870\,GHz and are 330\,GHz wide; coherent population trapping has been observed\,\cite{Kolesov2005} in this system. A single carbene molecule at liquid-helium temperature has resolved spin-selective transitions 1.555\,GHz apart\,\cite{Roggors2026}. In an ensemble of Cr(IV) molecules, by contrast, the inhomogeneous width of 150\,GHz exceeds the ground-state splitting of 3.6\,GHz; spin-selective excitation addressed only a narrow subensemble selected by the laser frequency\,\cite{Bayliss2020}. For the \NV{} transitions considered here, $\zeta_\perp\gtrsim1$ is reached at cryogenic temperatures (Sec.\,\ref{sec:zeta}).

A large spin-orbit splitting alone does not provide a dark resonance. In SnV$^-$, the excited-state spin-orbit splitting of 3.0\,THz is comparable to the room-temperature widths of single centers, about 2--5\,THz\,\cite{Gorlitz2020}, so that $\zeta_\parallel$ is between about 0.6 and 1.5. In zero field or in a field along the symmetry axis, this splitting shifts the spin sublevels without mixing them. Light therefore excites the two ground spin states to different excited levels, and no $\Lambda$ system forms. A magnetic field off the symmetry axis tilts the spin quantization axes of the ground and excited states by different angles, so that spin-flipping transitions become allowed and a $\Lambda$ system forms. At 4\,K the lines of SiV$^-$ and SnV$^-$ are lifetime-limited, about 0.1\,GHz and 35\,MHz wide\,\cite{Jahnke2015,Trusheim2020}, and dark resonances have been observed in this way\,\cite{Rogers2014SiV,Debroux2021,Chen2026PbV}.

\section{Conclusion and outlook}
\label{sec:conclusion}

We have measured the rotation and ellipticity of oriented \NV{} spins at 430\,K over the whole vibronic band, from 421 to 780\,nm, and near the ZPL at 350--430\,K. Between 480 and 670\,nm, the two spectra are Kramers-Kronig transforms of each other within 4\% of the peak rotation and 6\% of the peak ellipticity.

Even when phonons obscure the fine structure, we can distinguish the two spin orientations by Faraday rotation across the vibronic band. For a fully oriented spin the two circular absorption centroids are separated by the electronic spin-orbit splitting. This constraint applies to the sum over all final states. To determine how the spin dependence is distributed within the band, we compare the ZPL with the adjacent sideband and with the band as a whole.

At 430\,K the ZPL shift is $(6\pm3)\%$ of the adjacent sideband shift and $(3.0\pm1.3)\%$ of the band shift. The degree of spin orientation cancels in both ratios. The 28-fold reduction in width from the band to the ZPL thus brings little change in the ratio of shift to width. In the model of Appendix\,\ref{app:vibronic}, orbital hops broaden each circular component without averaging its shift to zero.

For both the band and the ZPL, the spin-dependent shift is of order $10^{-4}$ of the optical width. Faraday rotation and the vector light shift are first order in this ratio. When absorption limits the readout, the anti-Stokes side is particularly favorable. From 669 to 780\,nm the measured rotation falls by a factor of about four, whereas we estimate a decrease by a factor of about 900 in the absorption by \NV{}.

A measurable Faraday rotation thus tells us that light distinguishes the two spin orientations. It tells us little about the contrast of a dark resonance. For the overlapping $A_1$ and $A_2$ transitions, the state dark for one is bright for the other. The contrast is then quadratic in the ratio $\zeta_\perp$ of the spin-mixing energy to the homogeneous optical width. For this pair we estimate a maximum absorption contrast of order $10^{-5}$ at room temperature. In this model, a contrast of a few percent calls for $\zeta_\perp$ of order 0.1.

The distinction between an energy shift and spin mixing allows us to compare atoms, molecules, and spin defects on the same footing (Table\,\ref{tab:systems}). Measuring the ZPL shift on cooling would connect our results at 430\,K to the Ham reduction at liquid-helium temperatures. By combining optical pumping and microwave spin reversal with polarimetry, one can also compare individual lines with the full absorption band in other spin defects with orbitally degenerate excited states, such as group-IV centers in diamond.

\section*{Data Availability}
The data that support the findings of this article are available from the authors upon reasonable request.

 \begin{acknowledgments}
We thank Victor M. Acosta for helpful discussions. This work was supported by the Deutsche Forschungsgemeinschaft (DFG, German Research Foundation) through grant INST 247/1094-1 and FKZ:~SFB~1552/1 (Project No. 465145163), and by the EU project HEU-RIA-MUQUABIS (Grant Agreement No. 101070546). We acknowledge support by the German Federal Ministry of Research, Technology and Space (BMFTR) within the Quantumtechnologien program via the DIAQNOS project (project no. 13N16455) and by the Helmholtz Association through the Quantum Sensing for Fundamental Physics project (QS4Physics) from the Innovation Pool of the research field Helmholtz Matter and from the Networking Funds through the Quantum Use Challenge Initiative (project QuBattery and QuBiopsy). The work of L.H.B. and M.B.P. was supported by the BMBF through QMED2-PHIP-NMR (Grant No.~03ZU2110CB) and QuE-MRT (Grant No.~13N16447), the European Research Council through the ERC Synergy Grant HyperQ (Grant No.~856432), and the EU through the projects C-QuENS (Grant No.~101135359) and RESQ (Grant No.~101297341).
G.W.M. acknowledges support from the EPSRC Q-BIOMED Hub (The UK Quantum Biomedical Sensing Research Hub, Grant No.~EP/Z533191/1) and the Science and Technology Facilities Council (STFC, Grant No.~ST/W006561/1). The work of G.W.M. and S.M.G. was supported by the ``Table-top experiments for fundamental physics'' program, sponsored by the Gordon and Betty Moore Foundation, Simons Foundation, Alfred P. Sloan Foundation, and John Templeton Foundation. This research is funded in part by the Gordon and Betty Moore Foundation through Grant GBMF12328, DOI \href{https://doi.org/10.37807/GBMF12328}{10.37807/GBMF12328}. This material is based upon work supported by the Alfred P. Sloan Foundation under Grant No.~G-2023-21130.
\end{acknowledgments}

\appendix
\section{Measurement details}
\label{app:exp}

\subsection{Apparatus and spin-odd signal}
\label{app:signal}
The pump is a continuous 532\,nm laser (Laser Quantum gem532). For the probe, we use an optical parametric oscillator (H\"ubner Photonics C-WAVE VIS, 450--650\,nm), external-cavity diode lasers (TOPTICA DL pro, 737, 780, 852, and 894\,nm), and frequency-doubled diode lasers (TOPTICA TA-SHG pro, 421 and 669\,nm). We record the two outputs of the Wollaston prism with a balanced photodetector (Thorlabs PDB210A) and the fluorescence with an avalanche photodiode (Thorlabs APD430A). We sweep the microwave frequency with a triangular waveform at 14.4\,MHz/ms and average 8192 periods. The magnetic field of $(67\pm5)$\,G makes an angle of $(12\pm6)^\circ$ with $[111]$ and separates the resonances of the four orientation classes [Fig.\,\ref{fig:setup}(d)].

We fit each axial resonance with a Lorentzian on a linear background and use its signed area, $\pi A_{\rm r}\Gamma/2$, where $A_{\rm r}$ is the height and $\Gamma$ the full width at half maximum. The spins follow the microwave sweep with a delay, which lowers and broadens each resonance but leaves its area unchanged; we therefore use areas rather than heights. The areas from the two sweep directions agree within 4\%. When we repeat the sweep at 1\,Hz instead, the ratio of the polarimeter area to the fluorescence area changes by less than 5\%.

In Sec.\,\ref{sec:signal}, we divide the polarimeter area by the fluorescence area to remove the population that the microwaves transfer, which depends on the microwave power and on the sweep. The fluorescence measures the depletion of $m_s=0$, $\mathcal{D}=-\Delta\rho_0$, and the rotation measures the orientation $\mathcal{O}=\Delta\rho_{+1}-\Delta\rho_{-1}$, where $\Delta\rho_m$ is the change of the population of $m_s=m$ caused by the microwaves. On the transition to $m_s=\pm1$, the microwaves transfer population at a rate $J(t)$, which raises $\mathcal{D}$ and $\pm\mathcal{O}$ equally. Each quantity then decays at its own rate, $\Gamma_{\mathcal D}$ or $\Gamma_{\mathcal O}$:
\begin{equation}
\frac{d\mathcal{D}}{dt}=J-\Gamma_{\mathcal D}\mathcal{D},\qquad
\frac{d\mathcal{O}}{dt}=\pm J-\Gamma_{\mathcal O}\mathcal{O}\,.
\label{eq:rateDO}
\end{equation}
Both quantities vanish before and after the resonance, so that integration of Eq.\,(\ref{eq:rateDO}) gives $\int\mathcal{D}\,dt=\int J\,dt/\Gamma_{\mathcal D}$ and $\int\mathcal{O}\,dt=\pm\int J\,dt/\Gamma_{\mathcal O}$, and
\begin{equation}
\frac{\int\mathcal{O}\,dt}{\int\mathcal{D}\,dt}=\pm\frac{\Gamma_{\mathcal D}}{\Gamma_{\mathcal O}}\,.
\label{eq:areaRatio}
\end{equation}
The transferred population cancels in this ratio. Optical pumping through the intersystem crossing\,\cite{Robledo2011} and spin-lattice relaxation\,\cite{Jarmola2012} return population to $m_s=0$ and contribute to both rates. Relaxation between $m_s=+1$ and $-1$\,\cite{Myers2017} changes $\mathcal{O}$ but not $\mathcal{D}$ and contributes only to $\Gamma_{\mathcal O}$. The ratio therefore depends on the pump power, the magnetic field, and the temperature, and only weakly on the probe power (Appendix\,\ref{app:linearity}). It is the same at all probe wavelengths and cancels in the ratios of Appendix\,\ref{app:checks}. As a test, we changed the microwave power so that the fluorescence contrast varied fivefold. Near the ZPL, the area ratio then varied by 11\% rms, without a systematic trend.

\subsection{Probe linearity and Kramers-Kronig transforms}
\label{app:linearity}
The Kramers-Kronig relations hold for a response that is linear in the probe field\,\cite{Lucarini2005}; the rotation angle is then independent of the probe power. Probe light of high power would itself excite the centers and reduce the orientation that it measures. We therefore varied the probe power at a fixed pump power. Between 1 and 30\,mW, the transmission changed by less than 7\% per tenfold increase of the probe power. At 637.2\,nm, the rotation angle stayed constant within 4\% between 4 and 14\,mW and was $(8\pm4)\%$ smaller at 23\,mW. The probe light therefore changes the measured spectra by at most about 10\%.

For the Kramers-Kronig transforms of Sec.\,\ref{sec:kk}, we need the rotation and the ellipticity at all photon energies, but we measured them only between 1.39 and 2.95\,eV (894 and 421\,nm). As is usual for a finite spectrum\,\cite{Lucarini2005}, we continue both signals linearly to zero outside this range and estimate the effect of the unmeasured part with two choices. On the low-energy side, both signals vanish within the noise at 852 and 894\,nm, and the continuation reaches zero at 1.30\,eV. On the high-energy side, both signals are still finite at 421\,nm, and we end the continuation at 3.1 or at 3.6\,eV. The two choices change the transforms by less than 2\% of their peak values, and we use their average. Within the measured range, we represent each spectrum by a cubic smoothing spline\,\cite{Reinsch1967}, with each point weighted by its error bar in Fig.\,\ref{fig:spectra} (Appendix\,\ref{app:polarimetry}). In the broad band, the spectra vary over tens of nanometers, and the spline averages the scatter between neighboring points. The structure at the ZPL, however, is only a few nanometers wide, and the same smoothing would flatten it. Between 635 and 641\,nm, where the structure is steepest, neighboring points are 0.5--1.5\,nm apart, so that the measured points resolve it by themselves. Between 632 and 646\,nm, we therefore set the smoothing weight to zero, and the spline passes through the measured points.

\subsection{Absorption and temperature}
\label{app:absorption}
Near the ZPL, where the absorption changes steeply, we measured it at 31 probe wavelengths between 625 and 645\,nm, at a pump power of 2.2\,W. At 737 and 780\,nm, the measured absorption, 0.13 and 0.07\,cm$^{-1}$, is close to the resolution of our transmission measurement: a 1\% difference of the surface reflection or of the collection efficiency between two wavelengths changes the apparent absorption by about 0.1\,cm$^{-1}$. We therefore do not attribute these two values to \NV. Instead, we obtain the \NV{} absorption beyond 669\,nm from that at 669\,nm with the Kennard-McCumber relation (Appendix\,\ref{app:interface}).

\begin{figure}[!tp]
\includegraphics[width=\columnwidth]{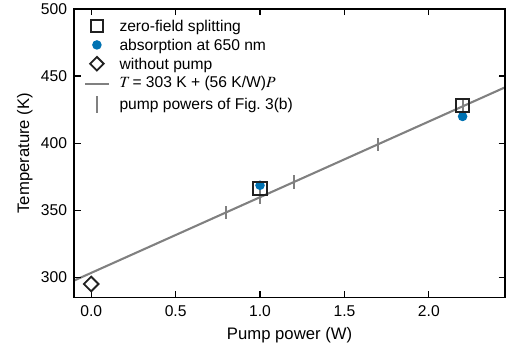}
\caption{Temperature of the diamond against pump power $P$. Squares: zero-field splitting of the ground state (main method). Dots: absorption at 650\,nm (cross-check). Diamond-shaped symbol: without the pump. Line: straight line fitted to all readings, $T=303\,\mathrm K+(56\,\mathrm{K/W})P$, which we use to convert pump power into temperature. Ticks: pump powers of Fig.\,\ref{fig:zpl}(b).}
\label{fig:temperature}
\end{figure}
The zero-field splitting $D$ of the ground state decreases on warming\,\cite{Acosta2010}; we convert it into temperature with the dependence measured in Ref.\,\cite{Cambria2023}. As a cross-check, we use the absorption at 650\,nm, 38\,meV below the ZPL. Light at this energy is absorbed together with a thermal phonon, so the absorption rises with the phonon occupation $n(T)=[\exp(\hbar\Omega/k_BT)-1]^{-1}$, where we treat the phonons as a single mode with $\hbar\Omega=38$\,meV\,\cite{Davies1974,Tran2019}. We divide the absorption with the pump on by that without the pump, measured at 295\,K. This ratio does not depend on the \NV{} concentration or on the transition strength and equals $n(T)/n(295\,{\rm K})$, from which we obtain $T$. The two readings differ by 3\,K at 1.0\,W and by 8\,K at 2.2\,W, in opposite directions. A straight line fitted to both readings and to 295\,K without the pump converts pump power into temperature (Fig.\,\ref{fig:temperature}); all readings lie within 9\,K of the line.

\subsection{Polarimeter}
\label{app:polarimetry}
Let \(F\) be the reading of the balanced polarimeter in angular units. In the rotation
setting of Sec.\,\ref{sec:polarimetry}, the axes of the wave plate are along those of the
Wollaston prism, at \(45^\circ\) and \(135^\circ\) to the incident polarization;
the reading is then \(F=-\theta\) for any retardance \(\eta\). In the
ellipticity setting, one plate axis is along the incident polarization
(\(0^\circ\)), and the plate delays the perpendicular component by \(\eta\). The rotation then contributes \(-\theta\cos\eta\) to the
reading, and the converted ellipticity adds \(\psi\sin\eta\). At
\(90^\circ\) the plate delays the parallel component instead; the rotation term
is unchanged and the ellipticity term changes sign. To first order in
\(\theta\) and \(\psi\),
\begin{equation}
F_{0^\circ}=-\theta\cos\eta+\psi\sin\eta\,,\qquad
F_{90^\circ}=-\theta\cos\eta-\psi\sin\eta\,.
\label{eq:analyzer}
\end{equation}
Subtracting the two readings removes the rotation term and leaves
\(2\psi\sin\eta\), so
\(\psi=(F_{0^\circ}-F_{90^\circ})/(2\sin\eta)\)\,\cite{Sutcliffe2021}.

In our experiment, both plates are zero-order quartz plates designed for 633\,nm (Thorlabs WPH10M-633 and WPQ10M-633); we calculate $\eta$ at each wavelength from the birefringence of quartz\,\cite{Ghosh1999}. At 570--610\,nm, where both plates can be used, the ellipticities measured with the half-wave plate method and with the quarter-wave plate method agree within 4\% on average.

We calibrate the rotation scale at 637\,nm by turning the half-wave plate through known angles of \(0.1^\circ\) with a motorized rotation mount (Thorlabs ELL14). The polarization then turns by twice this angle\,\cite{Carey2022}, and 1\,mV of the balanced
signal corresponds to 4.4\,$\mu$rad. The balanced signal is proportional to the probe power at the polarimeter and to the responsivity of the photodiodes\,\cite{JimenezMartinez2018}. Dividing it by the probe power
(Sec.\,\ref{sec:signal}) and by the specified responsivity\,\cite{PDB210} is
equivalent to normalizing the difference of the two photodiode outputs by
their sum, the usual normalization of a balanced
polarimeter\,\cite{Budker2002FM,Rose1997,Carey2022}, and it transfers the
637\,nm calibration to all wavelengths. The error bars in Fig.\,\ref{fig:spectra}
combine three contributions: the noise of each record; 4\% for the reproducibility of repeated
records and of the probe-power reading; and the uncertainty of the specified
responsivity, 3\% above 540\,nm and 10\% at 421\,nm. The Kramers-Kronig
comparison of Sec.\,\ref{sec:kk} uses no adjustable scale and therefore checks
this transfer between 580 and 670\,nm.

\section{Symmetry relations and moment theorems}
\label{app:theory}

\subsection{Master equation and spin-odd signal}
In the master equation referred to in Sec.\,\ref{sec:response}, the density matrix $\rho$ of the \NV{} center includes the ground triplet $^3A_2$, the excited triplet $^3E$, and the metastable singlets. The density matrix evolves as
\begin{equation}
\dot\rho=-\frac{i}{\hbar}\left[H,\rho\right]+\sum_k\left(O_k\rho O_k^\dagger-\tfrac12\{O_k^\dagger O_k,\rho\}\right)\,.
\label{eq:master}
\end{equation}
The Hamiltonian $H$ contains the spin Hamiltonians\,\cite{Doherty2011,Maze2011}
and the coherent drives by the microwave field and the light. The jump operators $O_k$ describe optical excitation
and decay, intersystem crossing\,\cite{Robledo2011,Tetienne2012}, orbital
transitions\,\cite{Fu2009}, and spin relaxation\,\cite{Jarmola2012}.

Here we show that the spin-odd signal is determined by the spin-orbit coupling of $^3E$ and not by the magnetic field or the ground state. Observing a rotation or an ellipticity requires that $\sigma^+$ and $\sigma^-$ light be absorbed differently, at different energies or with different strengths. The spin does not change in the optical transition, and $\sigma^\pm$ light excites the orbital $e_\pm$ with $L_z=\pm1$\,\cite{Doherty2011,Maze2011}. Only interactions with the orbital angular momentum $L_z$ of $^3E$ therefore make the $\sigma^+$ and $\sigma^-$ absorption differ. There are two such interactions. The orbital Zeeman interaction with the field is the same for $m_s=+1$ and $-1$, so its contribution cancels in the spin-odd signal. The spin-orbit interaction $-\lambda L_zS_z$ changes sign with $m_s$ and therefore produces the spin-odd signal. The other spin terms, the spin Zeeman interactions and the zero-field splittings of both triplets, shift the $\sigma^+$ and $\sigma^-$ absorption together. The ground state $^3A_2$ has no orbital angular momentum. Its spin-orbit coupling acts only in second order, through the zero-field splitting and the $g$ factor of $^3A_2$\,\cite{Doherty2013}. Like the other spin terms, this second-order term shifts the $\sigma^+$ and $\sigma^-$ absorption together. The field affects the spin-odd signal only through the difference $\Delta g\approx0.01$ between the spin $g$ factors of $^3E$ and $^3A_2$\,\cite{Fuchs2008}. Because of this difference, the optical transitions of $m_s=+1$ and $-1$, with their orbital Zeeman shifts, lie $2\Delta g\,\mu_BB\approx2$\,MHz apart at 70\,G. This separation is $10^{-6}$ of the width of the ZPL. We therefore neglect this contribution.

\subsection{First-moment theorem}
The first-moment theorem, Eq.\,(\ref{eq:moment}), was derived in Ref.\,\cite{Henry1965}; here we summarize why it holds for \NV. Because the electron is excited before the nuclei move (the Franck-Condon principle), the centroid of a band, its first moment divided by its area, equals the mean energy of the excited state that the light prepares, measured from the initial state\,\cite{Lax1952,Henry1965}. A $\sigma^\pm$ photon prepares the orbital $e_\pm$ of $^3E$, with $L_z=\pm1$, at the nuclear configuration of the initial state and with the spin unchanged. In the Condon approximation, in which the transition dipole does not depend on the nuclear coordinates, $\sigma^+$ and $\sigma^-$ photons prepare their orbitals with equal weight\,\cite{Henry1965,Stephens1970}. The Jahn-Teller interaction and transverse strain couple $e_+$ to $e_-$ and have no diagonal matrix elements in this basis, so they redistribute absorption within each circular band without moving its centroid\,\cite{Henry1965}. Totally symmetric vibrations move both centroids equally. Apart from the orbital Zeeman shift, which is the same for $m_s=+1$ and $-1$, the two centroids therefore differ by the spin-orbit energy alone, $\bar E_--\bar E_+=2\bar\lambda m_s$, where $\bar\lambda$ is $\lambda$ averaged over the nuclear coordinates of the initial state. This relation holds for each initial vibrational level separately, with $\bar\lambda$ averaged over that level.

\section{First moment of the band}
\label{app:size}
\label{app:checks}
By Eq.\,(\ref{eq:moment}), the centers of gravity of the $\sigma^-$ and $\sigma^+$ absorption of the axial class are separated by $2\bar\lambda\SZ$. We express half of this separation as a frequency, $M=\bar\lambda\SZ/h$. The circular dichroism is obtained from the measured ellipticity, $\Delta\alpha=4\psi/L$\,\cite{Azzam1977}, and Eq.\,(\ref{eq:moment}) becomes
\begin{equation}
M=\frac{2}{hfL}
\frac{\int (E-\bar E)\psi(E)\,dE/E}
{\int\alpha(E)\,dE/E}\,,
\end{equation}
where $\psi$ is in radians and $f=3/8$ is the share of the axial class in the \NV{} absorption (Sec.\,\ref{sec:zpl}). We obtain $|M|\simeq3.9$\,GHz from spectra taken at one pump power, at the reference fluorescence contrast of 2.7\%.

The uncertainty of $M$ is about 10\%. It combines, in quadrature, the noise and the relative spectral calibration (4\%), the angular scale (3\%), and the strain birefringence of the diamond, which mixes a part of the rotation into the measured ellipticity (up to 5\%)\,\cite{Azzam1977}. It also includes the parts of the band outside the measured range, which we estimate by extending the spectra with a Boltzmann factor beyond 669\,nm\,\cite{Kennard1918,McCumber1964} (6\%) and below 421\,nm (4\%). Neutral NV$^0$ centers and the background (Sec.\,\ref{sec:polarimetry}) contribute to the absorption $\alpha$ but not to $\psi$. The measured $|M|$ is therefore slightly smaller than the value for \NV{} alone, by less than 7\%.

As a cross-check, we calculate the ellipticity from the measured rotation with the Kramers-Kronig relations\,\cite{Lucarini2005} and obtain $M=3.50$\,GHz instead of 3.89\,GHz. The difference comes from 421--480\,nm, where we measured the rotation only at the two ends. When we integrate both ellipticity spectra only up to 2.60\,eV (477\,nm), we obtain 2.6\,GHz from each.

\emph{Absolute scale.} The spin orientation cancels in the ratios $a_Z/a_{\rm SB}$ and $a_Z/\bar\lambda$. For the ZPL shift relative to the low-temperature value [Fig.\,\ref{fig:band}(c)] and for the spectra per fully oriented center (Fig.\,\ref{fig:interface}), we use measured $\bar\lambda/h$ of Ref.\,\cite{CompanionC} instead of theoretical calculated values.

\section{Zero-phonon line}
\label{app:vibronic}

\subsection{Fit of the zero-phonon line}
We obtain $r_Z$ and $a_Z/\bar\lambda$ of Secs.\,\ref{sec:zpl} and \ref{sec:zpltheory} in two steps. We first fit a polynomial sideband and a Gaussian ZPL to the absorption at 598--650\,nm. The fitted ZPL widths are 3.2, 3.4, and 3.8\,THz at 295, 360, and 430\,K, with uncertainties of 0.2--0.4\,THz. At each temperature, a Gaussian leaves smaller residuals than a Lorentzian with the same number of parameters, and a Voigt profile converges to the Gaussian. A Lorentzian contribution of 1\,THz, the homogeneous width expected at room temperature\,\cite{Liu2021}, changes the fitted widths by only about 0.1\,THz. The homogeneous width is thus only a part of the measured width. Inhomogeneous broadening\,\cite{Liu2021} and unresolved zero-phonon transitions from thermally populated vibrational levels (Sec.\,\ref{sec:zpltheory}) also contribute.

We then fit the absorption together with 19 ellipticity and 12 rotation values at 630--650\,nm, with one center and one width of the ZPL. For the ellipticity, we use Eq.\,(\ref{eq:zplfit}). For the rotation, we use the Kramers-Kronig transform of the ZPL term\,\cite{Stephens1970} plus a smooth background from the sideband. At 430\,K, we obtain a width of $3.5\pm0.2$\,THz and $r_Z=0.063\pm0.006$ ($\chi^2=73$ for 56 degrees of freedom, with the absorption weighted by its scatter about the first fit).

We also vary the line shape from Gaussian to Lorentzian, the line center, the width, the polynomial, and the fit interval. All values of $r_Z$ lie within $0.06\pm0.03$, which we quote. We divide the fitted shifts by the first moment of the band (Appendix\,\ref{app:size}), taken at the same orientation, and obtain $a_{\rm SB}/\bar\lambda=0.50\pm0.05$ and $a_Z/\bar\lambda=0.030\pm0.013$. We determine the uncertainties of $a_Z/\bar\lambda$ and of the anti-Stokes shift in Fig.\,\ref{fig:zpl}(c) in the same way as that of $r_Z$.

\subsection{Two-branch model}
\label{app:twobranch}
For Fig.\,\ref{fig:hops}(b), we describe the orbital hops with the model of exchange narrowing\,\cite{HapperTang1973}. We consider two orbital branches $e_\pm$ of $^3E$, in which the spin-orbit term shifts the energy of $m_s=+1$ by $\mp\hbar\epsilon$. We denote by $c_\pm=\langle e_\pm,+1|\rho|e_\pm,0\rangle$ the coherence between the spin sublevels $m_s=+1$ and $0$ in the branch $e_\pm$, and by $k$ the rate of hops out of either branch. Because the hops do not act on the spin, we transfer the spin coherence between the branches at the rate $k$. In a frame rotating at the mean of the two precession frequencies, we have
\begin{equation}
\dot c_\pm=\pm i\epsilon c_\pm+k(c_\mp-c_\pm)\,.
\end{equation}
For $k\gg\epsilon$, we obtain a single line at the mean frequency, with the half width $\epsilon^2/(2k)$. This result reflects the effect of ``motional narrowing''.

For the optical coherence between the ground state and one branch of $^3E$, we include only the loss by the hops. The ground state $^3A_2$ has no orbital branches, so a hop changes only the excited state and does not preserve the optical coherence [Eq.\,(\ref{eq:master})]. We then obtain two lines at unchanged positions, with half widths increased by $k/2$, in angular frequency.

\section{Estimates for light-spin interfaces}
\label{app:interface}

\subsection{Raman coupling and dark resonances}
\label{app:raman}
Here we estimate how strongly light couples the two ground spin states in a Raman process. We consider the two levels $(|a\rangle\pm|b\rangle)/\sqrt2$ of Fig.\,\ref{fig:interface}(a), split by $2|V_\perp|$. The contributions of the two levels to the Raman amplitude have opposite signs. We add them and obtain an amplitude proportional to\,\cite{Happer1972,Cline1994}
\begin{align}
G_{ba}&=\frac12\left(\frac{1}{\bar\Delta-v-i\gamma}
-\frac{1}{\bar\Delta+v-i\gamma}\right)\nonumber\\
&=\frac{v}{(\bar\Delta-i\gamma)^2-v^2}\,,
\label{eq:green}
\end{align}
with $v=|V_\perp|/\hbar$, $\gamma=\pi\Delta\nu$, and $\bar\Delta$ the angular detuning from the midpoint. For $v\ll\gamma$, the two terms nearly cancel. Relative to the amplitude of a single excitation, of order $1/\gamma$, the Raman amplitude is therefore at most $v/\gamma=2\zeta_\perp$.

We now calculate the contrast of the dark resonance\,\cite{Happer1972,Fleischhauer2005}. For equal couplings at two-photon resonance, we write the excitation rates of the two ground-state superpositions $(|g\rangle\pm|g'\rangle)/\sqrt2$ as $R_\pm\propto[(\bar\Delta\mp v)^2+\gamma^2]^{-1}$. We assume weak excitation, equal repopulation of both superpositions, and ground-state relaxation slower than optical pumping. In the steady state, we then have $\varrho_+R_+=\varrho_-R_-$ for the populations $\varrho_\pm$ of the two superpositions. We compare the absorption with that for equal populations and obtain a decrease by the fraction
\begin{equation}
C_{\rm D}=\left(\frac{R_+-R_-}{R_++R_-}\right)^2
=\left(\frac{2\bar\Delta v}{\bar\Delta^2+v^2+\gamma^2}\right)^2\,.
\label{eq:contrastshape}
\end{equation}
At $|\bar\Delta|=\sqrt{v^2+\gamma^2}$, we obtain the maximum, Eq.\,(\ref{eq:cmax}).

\subsection{Information per absorbed photon}
\label{app:info}
In Sec.\,\ref{sec:readout}, we compare readout wavelengths by the information about $\SZ$ per photon absorbed by \NV{}. We detect each transmitted photon at one of the two outputs of the polarimeter, with the probabilities $q_{1,2}=[1\pm\sin(2\theta_1\SZ)]/2$. From these probabilities we obtain the Fisher information about $\SZ$ per detected photon\,\cite{BraunsteinCaves1994},
\begin{equation}
\sum_{i=1,2}\frac{1}{q_i}\left(\frac{\partial q_i}{\partial\SZ}\right)^2=4\theta_1^2\,.
\label{eq:detinfo}
\end{equation}
For independent photons, we add the information of all detected photons. If we detect a fraction $\mathcal T$ of the probe photons and \NV{} absorbs a fraction $P_{\rm NV}$, we obtain $\mathcal I_{\rm abs}=4\theta_1^2\mathcal T/P_{\rm NV}$ per photon absorbed by \NV{}.

\looseness=-1 For $m$ passes through the sample, we add the rotations and neglect reflection at the surfaces. If another defect absorbs a photon, we lose this photon for the detection, but the \NV{} spin is not reoriented. We denote by $d$ the optical depth of \NV{} for one pass and by $d_{\rm tot}$ the optical depth of all absorbers together, of which \NV{} contributes the fraction $d/d_{\rm tot}$. With the total optical depth $x=md_{\rm tot}$, we have $\mathcal T=e^{-x}$ and $P_{\rm NV}=(d/d_{\rm tot})(1-e^{-x})$, and we obtain
\begin{equation}
\mathcal I_{\rm abs}=4(m\theta_1)^2\,\frac{\mathcal T}{P_{\rm NV}}
=\frac{4x^2}{e^x-1}\,\frac{\theta_1^2}{d\,d_{\rm tot}}\,.
\label{eq:Iabs}
\end{equation}
At a fixed total optical depth $x$, we therefore compare wavelengths by $|\theta_1|/\sqrt{d\,d_{\rm tot}}$. If only \NV{} absorbs, $d_{\rm tot}=d$ and we obtain $|\theta_1|/d$, the figure of merit of Fig.\,\ref{fig:interface}(c).

We can use Eq.\,(\ref{eq:Iabs}) at any optical depth. The light that we detect has rotated in proportion to its path length even when the sample absorbs strongly, and we include the absorption through $\mathcal T$ and $P_{\rm NV}$. Our diamond is optically thick at the band maximum, where we measure $\alpha L=4.3$. On the anti-Stokes side, the diamond is optically thin: we measure $\alpha L=0.27$ at 669\,nm and estimate $d=3.0\times10^{-4}$ at 780\,nm. At 780\,nm, we measure a larger attenuation than we estimate for \NV{}. If we attribute the excess to other absorbers, we lose less than 1\% of the light to these absorbers in one pass, and $\mathcal I_{\rm abs}$ hardly changes. For many passes, we compare the wavelengths at the same $x$ by $|\theta_1|/\sqrt{d\,d_{\rm tot}}$. The ratio of this quantity at 780\,nm to that at the band maximum is about 900 if only \NV{} absorbs, and about 200 if other absorbers cause the excess attenuation at 780\,nm. The smaller ratio of about 40 in Sec.\,\ref{sec:readout} follows if we attribute all the attenuation at 780\,nm to \NV{}.

\subsection{Anti-Stokes absorption}
\label{app:antistokes}
Beyond 669\,nm, the measured absorption is comparable with its uncertainty (Appendix\,\ref{app:absorption}). We therefore obtain the \NV{} absorption there from its value at 669\,nm, which we attribute to \NV{}. We use the Kennard-McCumber relation between the absorption and the emission of a band in thermal equilibrium\,\cite{Kennard1918,McCumber1964} and obtain
\begin{equation}
\alpha_{\rm NV}(E)=\alpha_{\rm NV}(E_{669})\,u
\left(\frac{E_{669}}{E}\right)^2
\exp\!\left(\frac{E-E_{669}}{k_BT}\right)\,,
\end{equation}
where $u$ is the ratio of the photon emission rates per unit energy at $E$ and at $E_{669}=hc/(669\,{\rm nm})$. We take $u=1$ and vary it from 0.5 to 2 for the bars in Fig.\,\ref{fig:interface}(c), because the low-temperature emission rates at 737 and 780\,nm are within a factor of two of the rate at 669\,nm\,\cite{Alkauskas2014,Razinkovas2021}. At 430\,K, we obtain $\alpha_{\rm NV}(737\,{\rm nm})=0.031\,{\rm cm}^{-1}$ and $\alpha_{\rm NV}(780\,{\rm nm})=2.8\times10^{-3}\,{\rm cm}^{-1}$ from the measured $\alpha(669\,{\rm nm})=2.58\,{\rm cm}^{-1}$.

\subsection{Vector light shift}
\label{app:lightshift}
Both the rotation and the vector light shift are proportional to the difference of the polarizabilities for $\sigma^+$ and $\sigma^-$ light, and we derive Eq.\,(\ref{eq:duality}) by eliminating this difference. For $m_s=+1$, we define $\Delta\beta=\beta_+-\beta_-$; for $m_s=-1$, the difference has the opposite sign. For the rotation at full orientation\,\cite{Happer1972} and for the splitting of $m_s=+1$ and $-1$ in $\sigma^-$ light of intensity $I$\,\cite{HapperMathur1967}, we have
\begin{align}
\theta_1&=\frac{k_0LN_{\rm ax}}{4n_r\varepsilon_0}\,\mathrm{Re}\,\Delta\beta\,,\\
h\nu_{\rm LS}&=\frac{I}{2n_r\varepsilon_0c}\,\mathrm{Re}\,\Delta\beta\,,
\end{align}
where $k_0=\omega/c$ is the vacuum wave number and $n_r$ is the refractive index of diamond. We eliminate $\mathrm{Re}\,\Delta\beta$ with the photon flux $\Phi=I/(\hbar\omega)$ and obtain Eq.\,(\ref{eq:duality}).

\section{Symbols and physical quantities}
\label{app:symbols}
\newcommand{\symM}[1]{\parbox[t]{0.46\textwidth}{\raggedright\hangindent=1em\hangafter=1\strut #1\strut}}
\newcommand{\symV}[1]{\parbox[t]{0.25\textwidth}{\raggedright\hangindent=1em\hangafter=1\strut #1\strut}}
\newcommand{\symG}[1]{\multicolumn{4}{c}{\emph{#1}}}
Tables\,\ref{tab:symexp}--\ref{tab:symint} list the symbols used in this paper, with their units or values and the place where each is defined or first used.

We use the following conventions. The quantities $\lambda$, $\bar\lambda$, $a$, $V$, $\Delta$, $W$, and $E$ are energies; divided by $h$, they are given as frequencies in Hz. The widths $\Gamma$, $\Gamma_Z$, and $\Delta\nu$ are frequencies in Hz. The quantities $\omega$, $\gamma$, $\epsilon$, $v$, and $\bar\Delta$ are angular frequencies in rad\,s$^{-1}$. The superscripts and subscripts $\pm$ of $\sigma$, $\alpha$, $\chi$, $\tilde n$, $\beta$, $\bar E$, and $\omega$ refer to the helicity of the light; those of $e$ and $c$ refer to the orbital branch of $^3E$, those of $\nu$ and $s$ to the microwave transition to $m_s=\pm1$, and those of $R$ and $\varrho$ to the two superpositions of the ground states. The constants $h=2\pi\hbar$, $c$, $k_B$, $\mu_B$, and $\varepsilon_0$ are the Planck constant, the speed of light in vacuum, the Boltzmann constant, the Bohr magneton, and the vacuum permittivity.

The strength $S_Z$ of the ZPL is not related to the spin projection $S_z$. The letter $F$ in ``$F$ center'' and ``$F^+$ center'' is the name of a color center.

\begin{table*}[!tp]
\caption{Symbols of the measurement. Values without a reference are those of this work, at 430\,K unless stated otherwise.}
\label{tab:symexp}
\footnotesize
\setlength{\extrarowheight}{1.5pt}
\begin{ruledtabular}
\begin{tabular}{llll}
Symbol & Meaning & Unit or value & Defined in\\
\hline
\symG{Spins and microwaves}\\
$S_z$, $m_s$ & \symM{Projection of the electron spin on the NV axis $z$, in units of $\hbar$, and its eigenvalue} & \symV{$m_s=0,\pm1$} & Sec.\,\ref{sec:sample}\\
$\rho_{m_s}$ & \symM{Population of the ground-state sublevel $m_s$ in the axial class} & \symV{0 to 1} & Eq.\,(\ref{eq:orientation})\\
$\langle S_z\rangle$ & \symM{Spin orientation of the axial class, $\rho_{+1}-\rho_{-1}$} & \symV{$-1$ to 1} & Eq.\,(\ref{eq:orientation})\\
$D$ & \symM{Zero-field splitting of the ground state} & \symV{About 2.87\,GHz} & Appendix\,\ref{app:absorption}\\
$B$, $B_\parallel$ & \symM{Magnetic field and its component along the NV axis} & \symV{$(67\pm5)$\,G at $(12\pm6)^\circ$ to $[111]$ [Fig.\,\ref{fig:setup}(d)]} & Sec.\,\ref{sec:sample}\\
$\nu_\pm$ & \symM{Microwave frequencies of the resonances $m_s=0\leftrightarrow\pm1$ of the axial class} & \symV{GHz} & Sec.\,\ref{sec:sample}\\
$C$ & \symM{Fluorescence contrast: relative depth of the fluorescence dip at resonance} & \symV{2.7\% (reference)} & Sec.\,\ref{sec:signal}\\
$A_{\rm r}$, $\Gamma$ & \symM{Height and full width at half maximum of a fitted microwave resonance} & \symV{mV, MHz} & Appendix\,\ref{app:signal}\\
$\Delta\rho_m$ & \symM{Change of the population of $m_s=m$ caused by the microwaves} & \symV{$-1$ to 1} & Appendix\,\ref{app:signal}\\
$\mathcal D$, $\mathcal O$ & \symM{Depletion of $m_s=0$, $-\Delta\rho_0$, and change of the orientation, $\Delta\rho_{+1}-\Delta\rho_{-1}$} & \symV{Dimensionless} & Appendix\,\ref{app:signal}\\
$J(t)$ & \symM{Rate at which the microwaves transfer population} & \symV{s$^{-1}$} & Eq.\,(\ref{eq:rateDO})\\
$\Gamma_{\mathcal D}$, $\Gamma_{\mathcal O}$ & \symM{Decay rates of $\mathcal D$ and $\mathcal O$} & \symV{s$^{-1}$} & Eq.\,(\ref{eq:rateDO})\\[5pt]
\symG{Polarimetry, absorption, and temperature}\\
$L$ & \symM{Path length of the probe light in the diamond} & \symV{1.05\,mm} & Eq.\,(\ref{eq:alpha})\\
$\omega$, $E$ & \symM{Angular frequency and photon energy of the probe light, $E=\hbar\omega$} & \symV{$E=1.39$--2.95\,eV} & Eq.\,(\ref{eq:kk})\\
$\theta$ & \symM{Rotation of the probe polarization; in the spectra, the spin-odd part at $C=2.7\%$} & \symV{$|\theta|\le40\,\mu$rad} & Sec.\,\ref{sec:signal}\\
$\psi$ & \symM{Ellipticity, $\Delta\alpha L/4$; in the spectra, the spin-odd part at $C=2.7\%$} & \symV{$\mu$rad} & Sec.\,\ref{sec:sample}\\
$s_\pm$ & \symM{Polarimeter area at $\nu_\pm$ divided by the probe power and by the area of the fluorescence dip} & \symV{Normalized signal} & Sec.\,\ref{sec:signal}\\
$F_o$ & \symM{Spin-odd signal, $(s_--s_+)/2$} & \symV{Same as $s_\pm$} & Eq.\,(\ref{eq:Fo})\\
$F$, $F_{0^\circ}$, $F_{90^\circ}$ & \symM{Reading of the polarimeter in angular units; the subscript is the angle between the plate axis and the incident polarization} & \symV{$\mu$rad} & Eq.\,(\ref{eq:analyzer})\\
$\eta$ & \symM{Retardance of the wave plate} & \symV{rad} & Eq.\,(\ref{eq:analyzer})\\
$\alpha$ & \symM{Absorption coefficient of the diamond} & \symV{$\le41$\,cm$^{-1}$} & Eq.\,(\ref{eq:alpha})\\
$\alpha_\pm$, $\Delta\alpha$ & \symM{Absorption coefficients for $\sigma^\pm$ light, and circular dichroism $\alpha_--\alpha_+$} & \symV{cm$^{-1}$} & Sec.\,\ref{sec:sample}\\
$P_0$, $P_t$ & \symM{Incident and transmitted probe power} & \symV{mW} & Sec.\,\ref{sec:polarimetry}\\
$\mathcal T$, $\mathcal T_{894}$ & \symM{Transmission $P_t/P_0$, and its value at 894\,nm} & \symV{0 to 1} & Eq.\,(\ref{eq:alpha})\\
$\tilde n_\pm$ & \symM{Complex refractive indices for $\sigma^\pm$ light} & \symV{Dimensionless} & Sec.\,\ref{sec:kk}\\
$P$ & \symM{Pump power} & \symV{0.8--2.2\,W} & Sec.\,\ref{sec:sample}\\
$T$ & \symM{Temperature of the diamond} & \symV{350--430\,K} & Sec.\,\ref{sec:sample}\\
$\hbar\Omega$, $n(T)$ & \symM{Energy and thermal occupation of the phonon absorbed together with 650\,nm light} & \symV{$\hbar\Omega=38$\,meV} & Appendix\,\ref{app:absorption}\\
\end{tabular}
\end{ruledtabular}
\end{table*}

\begin{table*}[!tp]
\caption{Symbols of the electronic structure of \NV{} and of the vibronic band. Values without a reference are those of this work, at 430\,K unless stated otherwise.}
\label{tab:symband}
\footnotesize
\setlength{\extrarowheight}{1.5pt}
\begin{ruledtabular}
\begin{tabular}{llll}
Symbol & Meaning & Unit or value & Defined in\\
\hline
\symG{Electronic states and spin-orbit interaction}\\
$^3A_2$, $^3E$ & \symM{Ground and excited spin triplets of \NV{}} & \symV{$S=1$} & Sec.\,\ref{sec:response}\\
$L_z$, $e_\pm$ & \symM{Projection of the orbital angular momentum on the NV axis, in units of $\hbar$, and the orbitals of $^3E$ with $L_z=\pm1$} & \symV{$L_z=\pm1$} & Sec.\,\ref{sec:response}\\
$e_x$, $e_y$ & \symM{Real orbitals of $^3E$ at a fixed distortion} & \symV{$\langle L_z\rangle=0$} & Sec.\,\ref{sec:3E}\\
$\lambda$ & \symM{Intrinsic axial spin-orbit energy of $^3E$, defined by the term $-\lambda L_zS_z$} & \symV{$\lambda/h=16$--27\,GHz\,\cite{Thiering2017,Jin2025,Benedek2025}} & Eq.\,(\ref{eq:shift})\\
$\bar\lambda$ & \symM{$\lambda$ averaged over the initial nuclear configurations; spin-orbit shift of the band} & \symV{$h/\bar\lambda\approx37$\,ps\,\cite{CompanionC}} & Eq.\,(\ref{eq:moment})\\
$p$ & \symM{Ham reduction factor of the lowest vibronic doublet of $^3E$} & \symV{$p\lambda/h=5.33\pm0.03$\,GHz\,\cite{Batalov2009,Bassett2014}} & Sec.\,\ref{sec:3E}\\
$\omega_0$, $\omega_\pm(m_s)$ & \symM{Angular frequencies of the optical transition without the spin-orbit term, and of the $\sigma^\pm$ transitions from $m_s$} & \symV{rad\,s$^{-1}$} & Eq.\,(\ref{eq:shift})\\
$\gamma$ & \symM{Half width at half maximum of an optical line in angular frequency, $\pi\Delta\nu$} & \symV{rad\,s$^{-1}$} & Eq.\,(\ref{eq:twolevel})\\
$\chi_\pm$, $\chi_\pm^{(m_s)}$, $\chi_0$ & \symM{Susceptibilities of the axial class for $\sigma^\pm$ light, of a spin in $m_s$, and without the spin-orbit term} & \symV{Dimensionless} & Eq.\,(\ref{eq:symmetry})\\
$\Delta g$ & \symM{Difference between the spin $g$ factors of $^3E$ and $^3A_2$} & \symV{0.01\,\cite{Fuchs2008}} & Appendix\,\ref{app:theory}\\
$\rho$, $H$, $O_k$ & \symM{Density matrix, Hamiltonian, and jump operators of the \NV{} center} & \symV{$\cdots$} & Eq.\,(\ref{eq:master})\\[5pt]
\symG{Band, zero-phonon line, and vibrations}\\
$a$, $a_Z$, $a_{\rm SB}$ & \symM{Spin-orbit shift of a transition, of the ZPL, and of the sideband at 630--650\,nm: half the separation of the $\sigma^-$ and $\sigma^+$ components for $m_s=+1$} & \symV{$a_Z/\bar\lambda=0.030\pm0.013$, $a_{\rm SB}/\bar\lambda=0.50\pm0.05$} & Eq.\,(\ref{eq:zplfit})\\
$r_Z$ & \symM{Ratio of the shifts, $a_Z/a_{\rm SB}$} & \symV{$0.06\pm0.03$} & Eq.\,(\ref{eq:rZ})\\
$\alpha_Z$, $\alpha_{\rm SB}$ & \symM{Contributions of the ZPL and of the sideband to $\alpha$} & \symV{cm$^{-1}$} & Eq.\,(\ref{eq:zplfit})\\
$S_Z$, $\Gamma_Z$ & \symM{Strength and width of the ZPL in absorption} & \symV{$\Gamma_Z=3.8$\,THz at 430\,K} & Sec.\,\ref{sec:zpl}\\
$f$ & \symM{Share of the axial class in the \NV{} absorption for light along $[111]$} & \symV{3/8} & Sec.\,\ref{sec:zpl}\\
$\bar E$, $\bar E_\pm$ & \symM{Centers of gravity of $\alpha/E$ and of $\alpha_\pm/E$} & \symV{eV} & Eq.\,(\ref{eq:moment})\\
$M$ & \symM{First moment of the band dichroism as a frequency, $\bar\lambda\langle S_z\rangle/h$} & \symV{$|M|\simeq3.9$\,GHz at $C=2.7\%$} & Appendix\,\ref{app:size}\\
$W$ & \symM{Standard deviation of the photon energy in the band, weighted by $\alpha/E$} & \symV{0.18\,eV} & Sec.\,\ref{sec:hops}\\
$Q=(Q_x,Q_y)$, $\phi$ & \symM{Amplitude of the $e$ distortion, and its direction angle about the NV axis} & \symV{Length, rad} & Sec.\,\ref{sec:3E}\\
$F_{\rm JT}$ & \symM{Linear Jahn-Teller coupling constant} & \symV{Energy per length} & Sec.\,\ref{sec:3E}\\
$\Delta$ & \symM{Half the separation of the two potential sheets of $^3E$, $F_{\rm JT}|Q|$} & \symV{$2\Delta\simeq0.16$\,eV (rms)} & Sec.\,\ref{sec:3E}\\
$E_{\rm JT}$ & \symM{Jahn-Teller energy: depth of the lower sheet below the undistorted configuration} & \symV{41.8\,meV\,\cite{Thiering2017}} & Sec.\,\ref{sec:3E}\\
$\hbar\omega_e$ & \symM{Quantum of the effective $e$ vibration of $^3E$} & \symV{77.6\,meV\,\cite{Thiering2017}} & Sec.\,\ref{sec:3E}\\
$\ell$, $j$ & \symM{Vibrational angular momentum, and vibronic angular momentum $\ell+L_z/2$, in units of $\hbar$} & \symV{$j$ half-integer} & Sec.\,\ref{sec:3E}\\
$c_\pm$ & \symM{Coherence $\langle e_\pm,+1|\rho|e_\pm,0\rangle$ between the spin sublevels $m_s=+1$ and $0$ in the orbital branch $e_\pm$ of $^3E$} & \symV{Dimensionless} & Appendix\,\ref{app:twobranch}\\
$\epsilon$ & \symM{Half the difference of the spin precession frequencies in the branches $e_-$ and $e_+$, in angular frequency} & \symV{rad\,s$^{-1}$} & Appendix\,\ref{app:twobranch}\\
$k$ & \symM{Rate of hops out of either orbital branch} & \symV{s$^{-1}$} & Appendix\,\ref{app:twobranch}\\
\end{tabular}
\end{ruledtabular}
\end{table*}

\begin{table*}[!tp]
\caption{Symbols of the light-spin interfaces. Values without a reference are those of this work, at 430\,K unless stated otherwise.}
\label{tab:symint}
\footnotesize
\setlength{\extrarowheight}{1.5pt}
\begin{ruledtabular}
\begin{tabular}{llll}
Symbol & Meaning & Unit or value & Defined in\\
\hline
\symG{Spin mixing and dark resonances}\\
$V_\parallel$, $V_\perp$, $V$ & \symM{Spin-diagonal energy, spin-mixing matrix element, and either of the two} & \symV{$|V_\perp|/h=1.55$\,GHz\,\cite{Batalov2009,Doherty2011}} & Sec.\,\ref{sec:zeta}\\
$\Delta\nu$ & \symM{Optical full width: homogeneous width of a line, or width of the absorption envelope of the band} & \symV{1\,THz (ZPL, 295\,K)\,\cite{Liu2021}, 108\,THz (band)} & Eq.\,(\ref{eq:zeta})\\
$\zeta$, $\zeta_\parallel$, $\zeta_\perp$ & \symM{Ratio of a spin-dependent energy to the optical width, $V/(h\Delta\nu)$, formed with $|V_\parallel|$ or $|V_\perp|$} & \symV{$\zeta_\perp\approx1.5\times10^{-3}$ (ZPL, 295\,K)} & Eq.\,(\ref{eq:zeta})\\
$|g\rangle$, $|g'\rangle$ & \symM{Ground states $m_s=+1$ and $m_s=-1$ of the $\Lambda$ system} & \symV{$\cdots$} & Fig.\,\ref{fig:interface}(a)\\
$|a\rangle$, $|b\rangle$ & \symM{Excited configurations with $(L_z,S_z)=(-1,+1)$ and $(+1,-1)$} & \symV{$\cdots$} & Fig.\,\ref{fig:interface}(a)\\
$A_1$, $A_2$ & \symM{Excited levels, proportional to $|a\rangle-|b\rangle$ and $|a\rangle+|b\rangle$} & \symV{$\cdots$} & Sec.\,\ref{sec:zeta}\\
$E_x$ & \symM{Excited level of $^3E$ used in the $\Lambda$ system of Ref.\,\cite{Acosta2013}} & \symV{$\cdots$} & Sec.\,\ref{sec:coherent}\\
$\delta$ & \symM{Splitting of $A_1$ and $A_2$, $2|V_\perp|/h$} & \symV{3\,GHz} & Sec.\,\ref{sec:zeta}\\
$v$ & \symM{Spin-mixing matrix element in angular frequency, $|V_\perp|/\hbar$} & \symV{rad\,s$^{-1}$} & Eq.\,(\ref{eq:green})\\
$\bar\Delta$ & \symM{Angular detuning of the light from the midpoint of $A_1$ and $A_2$} & \symV{rad\,s$^{-1}$} & Eq.\,(\ref{eq:green})\\
$G_{ba}$ & \symM{Raman amplitude between $g$ and $g'$, up to a constant factor} & \symV{s} & Eq.\,(\ref{eq:green})\\
$R_\pm$, $\varrho_\pm$ & \symM{Excitation rates and populations of the superpositions $(|g\rangle\pm|g'\rangle)/\sqrt2$} & \symV{s$^{-1}$, dimensionless} & Eq.\,(\ref{eq:contrastshape})\\
$C_{\rm D}$, $C_{\rm D}^{\max}$ & \symM{Contrast of the dark resonance (fractional decrease of the absorption), and its maximum} & \symV{$C_{\rm D}^{\max}=9.6\times10^{-6}$ at 295\,K} & Eq.\,(\ref{eq:cmax})\\[5pt]
\symG{Dispersive readout and light shift}\\
$\theta_1$ & \symM{Rotation for full orientation, $\langle S_z\rangle=1$} & \symV{rad} & Sec.\,\ref{sec:readout}\\
$\alpha_{\rm NV}$, $d$ & \symM{Absorption coefficient of \NV{}, and its optical depth for one pass, $\alpha_{\rm NV}L$} & \symV{$\alpha_{\rm NV}=2.8\times10^{-3}$\,cm$^{-1}$ at 780\,nm} & Sec.\,\ref{sec:readout}\\
$q_1$, $q_2$ & \symM{Detection probabilities at the two outputs of the polarimeter} & \symV{0 to 1} & Eq.\,(\ref{eq:detinfo})\\
$d_{\rm tot}$ & \symM{Optical depth of all absorbers together for one pass} & \symV{Dimensionless} & Appendix\,\ref{app:info}\\
$m$, $x$ & \symM{Number of passes, and total optical depth, $md_{\rm tot}$} & \symV{Dimensionless} & Appendix\,\ref{app:info}\\
$P_{\rm NV}$, $\mathcal I_{\rm abs}$ & \symM{Fraction of the probe photons absorbed by \NV{}, and Fisher information about $\langle S_z\rangle$ per photon absorbed by \NV{}} & \symV{Dimensionless} & Appendix\,\ref{app:info}\\
$E_{669}$, $u$ & \symM{Photon energy at 669\,nm, and ratio of the photon emission rates per unit energy at $E$ and $E_{669}$} & \symV{1.85\,eV, $u=0.5$--2} & Appendix\,\ref{app:antistokes}\\
$\beta_\pm$, $\Delta\beta$ & \symM{Polarizabilities of an \NV{} center in $m_s=+1$ for $\sigma^\pm$ light, and $\beta_+-\beta_-$} & \symV{C\,m$^2$\,V$^{-1}$} & Appendix\,\ref{app:lightshift}\\
$N_{\rm ax}$ & \symM{Density of the \NV{} centers of the axial class} & \symV{cm$^{-3}$} & Eq.\,(\ref{eq:duality})\\
$I$, $\Phi$ & \symM{Intensity and photon flux of the light, $\Phi=I/(\hbar\omega)$} & \symV{W\,cm$^{-2}$, cm$^{-2}$\,s$^{-1}$} & Eq.\,(\ref{eq:duality})\\
$\nu_{\rm LS}$ & \symM{Vector light shift: energy of $m_s=+1$ minus that of $m_s=-1$, caused by the light, divided by $h$} & \symV{Hz} & Eq.\,(\ref{eq:duality})\\
$k_0$, $n_r$ & \symM{Vacuum wave number $\omega/c$, and refractive index of diamond} & \symV{cm$^{-1}$, dimensionless} & Appendix\,\ref{app:lightshift}\\
\end{tabular}
\end{ruledtabular}
\end{table*}

\end{document}